\documentclass[twocolumn]{aastex701}

\newcommand{\wmap}{\textit{WMAP}}
\newcommand{\planck}{\textit{Planck}}
\graphicspath{{./}{figures/}}
\usepackage{amsmath}
\usepackage{bm}

\begin{document}

\title{Probing the AME and PAH Connection via Multi-Frequency PCA}

\author[orcid=0000-0002-5066-816X,gname=Elena,sname='de la Hoz']{Elena de la Hoz}
\altaffiliation{NASA Postdoctoral Program Fellow}
\affiliation{NASA Goddard Space Flight Center, 8800 Greenbelt Rd, Greenbelt, MD 20771, USA.}
\email[show]{elena.delahozlopez-collado@nasa.gov}  

\author[0000-0001-9835-2351]{Alan Kogut}
\affiliation{NASA Goddard Space Flight Center, 8800 Greenbelt Rd, Greenbelt, MD 20771, USA.}
\email{alan.j.kogut@nasa.gov}

\author[0000-0003-0016-0533]{David T. Chuss}
\affiliation{Department of Physics, Villanova University, 800 E. Lancaster Ave., Villanova, PA 19085, USA}
\email{david.chuss@villanova.edu}

\author[0000-0003-3922-1487]{Danielle Sponseller} 
\affiliation{Department of Physics and Astronomy, Chalmers University of Technology, Gothenburg, Sweden}
\email{danielle.sponseller@chalmers.se}

\author[0009-0001-4986-4235]{Dylan A. Wolf}
\affiliation{Department of Physics, Villanova University, 800 E. Lancaster Ave., Villanova, PA 19085, USA}
\email{dylan.wolf@villanova.edu}
%\author[orcid=0000-0000-0000-0002,gname=Bosque, sname='Sur America']{Forrest Sur Am\'{e}rica} 
% \altaffiliation{Las Campanas Observatory}
% \affiliation{Universidad de Chile, Department of Astronomy}
% \email{fakeemail2@google.com}

% \author[gname=Savannah,sname=Africa]{S. Africa}
% \affiliation{South African Astronomical Observatory}
% \affiliation{University of Cape Town, Department of Astronomy}
% \email{fakeemail3@google.com}

% \author{River Europe}
% \affiliation{University of Heidelberg}
% \email{fakeemail4@google.com}

% \author[0000-0000-0000-0003,sname=Asia,gname=Mountain]{Asia Mountain}
% \altaffiliation{Astrosat Post-Doctoral Fellow}
% \affiliation{Tata Institute of Fundamental Research, Department of Astronomy}
% \email{fakeemail5@google.com}

%\author[0000-0000-0000-0004]{Coral Australia}
%\affiliation{James Cook University, Department of Physics}
%\email{fakeemail6@google.com}

%\author[gname=IceSheet]{Penguin Antarctica}
%\affiliation{Amundsen–Scott South Pole Station}
%\email{fakeemail7@google.com}

%\collaboration{all}{The Terra Mater collaboration}

\begin{abstract}

While Polycyclic Aromatic Hydrocarbons (PAHs) are leading candidates for the spinning dust carriers responsible for Anomalous Microwave Emission (AME), confirming this connection is observationally challenging because AME, PAHs, and thermal emission from large dust grains are largely co-located in the interstellar medium, leading to strong mutual correlations. 
In this work, we break these degeneracies by applying Principal Component Analysis (PCA) to multi-frequency maps from Haslam, \wmap, and \planck.
Since PCA generates mutually orthogonal components, and thermal dust emission dominates in the millimeter regime, the primary component absorbs this emission, leaving the remaining components dust-uncorrelated. 
Using a parametric-to-PCA framework, we identify a dust-uncorrelated component dominated by AME. 
We find robust spatial correlations in the Galactic Plane ($\rho \geq 0.5$) among our PCA AME component, dust-uncorrelated SPHEREx PAH tracers, and a dust-uncorrelated \planck-derived AME tracer.
This result is particularly compelling given that both our PCA-derived component and the \planck\ AME template contain residual contamination. The former from mathematical mixing inherent to PCA, and the latter from other low-frequency foregrounds, like the microwave Haze.
Extending our analysis to dense molecular clouds from the \planck\ Galactic Cold Clumps catalog, we find that approximately 60\% of the sources correlate more with the SPHEREx PAH tracer than with thermal dust, and around 89\% if we only study sources with strong preference.  
Ultimately, we demonstrate that the observed correlation between AME and PAHs is independent of their individual strong correlations with large thermal dust grains, strongly favoring PAHs as the physical carriers of diffuse AME.

\end{abstract}

%\keywords{Anomalous microwave emission (22), Polycyclic aromatic hydrocarbons (1280), Interstellar dust (836), Cosmic microwave background foregrounds (325), Molecular clouds (1049), Principal component analysis (1197)}

\section{Introduction} \label{sec:intro}
Anomalous Microwave Emission (AME) was originally discovered in the 1990s as a dust-correlated excess in the microwave sky that could not be explained with known Galactic components such as synchrotron, free--free, or thermal dust emission \citep{kogut1996ame,leitch1997ame}. While its exact physical origin remains an active area of research, AME is now known to contribute substantially to the Galactic diffuse emission at frequencies of approximately 10--60\,GHz, with a spectrum that typically peaks near 20--30\,GHz \citep{dickinson2018ame_review}. Since its discovery, AME has been detected both in extragalactic environments and as diffuse emission, showing significant  variations in its amplitude and spectral shape \citep{planck2014ame_catalog,fernandez-torreiro2023MNRASame_galacticplane,cepeda-arroita2026sed_ame_clouds}. 

Identifying the specific emission mechanism responsible for AME offers insights for both galactic astrophysics and precision cosmology. Astrophysically, it serves as a powerful probe of the smallest interstellar dust grains. Cosmologically, understanding AME is essential for mitigating foreground contamination in Cosmic Microwave Background (CMB) experiments. While no AME polarization has been detected in the bright regions studied so far, current limits remain dependent on the specific source and observing frequency \citep{genovasantos2017ame_polarization,gonzalezgonzalez2025ame_polarization}. If AME is even weakly polarized, failing to properly model and remove it could severely bias upcoming, highly sensitive searches for primordial CMB $B$ modes \citep{remazeilles2016ame_impact_cmb}.

The current leading explanation for AME is the spinning dust model \citep{erickson1957spinningdust,draine1998spinning_dust,alihaimoud2009spdust}. In this mechanism, rapidly rotating nanoparticles with permanent electric dipole moments emit radiation at microwave frequencies. The resulting microwave spectrum depends on the grain size and dipole moment distributions, as well as the gas density, temperature, ionization state, and local radiation field. Due to these dependencies, AME offers potential insight into grain properties and interstellar conditions, but it also complicates the definitive identification of its carriers \citep{alihaimoud2009spdust,hensley2017ame_spinning_dust_modelling}.

Polycyclic aromatic hydrocarbons (PAHs) are plausible spinning-dust carriers because they constitute an abundant population of very small carbonaceous particles\footnote{There are other possible spinning dust carriers, such as nanosilicate grains \citep{hensley2017ame_spinning_dust_modelling}.}. Observationally, PAHs are traced through their vibrational emission, which produces prominent infrared bands at 3.3, 6.2, 7.7, 8.6, and 11.3\,$\mu$m \citep{tielens2008pahs,draine2007dust_ir}. However, the intensity of these bands is not a direct measure of PAH abundance; it also depends heavily on the illuminating radiation field, molecular size distribution, and charge state \citep{draine2007dust_ir,tielens2008pahs}. Among these features, the 3.3\,$\mu$m band preferentially probes the smallest PAHs, making it particularly relevant for testing the spinning-PAH hypothesis \citep{chuss2022pah_ame}. However, because infrared vibrational emission and microwave rotational emission respond differently to local environmental conditions, even a common carrier may not yield a perfect spatial correlation.

Current observational tests of the AME--PAH correlation yielded mixed results. On one hand, several studies suggested a strong PAH link: \citet{ysard2010ame_pah} demonstrated that an all-sky AME map correlated more closely with 12\,$\mu$m emission than with 100\,$\mu$m emission (especially when correcting the mid-infrared tracer for the radiation field), while \citet{bell2019lambda_orionis} inferred a stronger association of AME with modeled PAH mass than with total dust mass in $\lambda$~Orionis. On the other hand, other analyses favored large-grain dust emission. Using the WISE 12\,$\mu$m map as a PAH tracer, \citet{hensley2016pah_ame} found that dust radiance was the best predictor of AME in their all-sky analysis, finding no relationship between PAH emission and fluctuations in AME per unit radiance. Similarly, both \citet{chuss2022pah_ame} in $\lambda$~Orionis and \citet{pare2026pah_ame} along the Galactic plane used DIRBE-based estimates of the 3.3\,$\mu$m feature and concluded that far-infrared dust emission was a stronger AME tracer. Recent work has highlighted the environmental complexity of this relationship. Among the 98 compact \planck\ AME sources, \citet{sponseller2025pah_ame} found that 17\% correlated better with DIRBE-derived PAHs than far-infrared dust, even though this fraction rose to 37\% for highly significant AME detections. Furthermore, a 144-cloud analysis by \citet{cepeda-arroita2026sed_ame_clouds} found that PAH tracers exhibit characteristic environmental dependencies and show a statistically significant correlation between AME and PAHs. 

Resolving these ambiguous results is now possible thanks to the Spectro-Photometer for the History of the Universe, Epoch of Reionization and Ices Explorer (SPHEREx), a NASA all-sky near-infrared spectroscopic survey \citep{Bock2026spherex}.  Spanning 0.75 to 5.0\,$\mu$m with a resolving power of $R \approx 35$ to 130, this continuous spectral coverage allows for the precise characterization of emission features. With the recent release of SPHEREx QR2 Level-2 data, new and highly accurate PAH tracers have been produced by \citet{cepeda-arroita2026spherex_pah}. These maps isolate the 3.3\,$\mu$m aromatic band and the adjacent 3.4--3.5\,$\mu$m aliphatic band using direct spectral fitting. This represents a significant advantage over previous broadband infrared measurements, which required complex modeling to separate PAH emission from stellar contamination, continuum emission, and zodiacal residuals \citep{chuss2022pah_ame,sponseller2025pah_ame,pare2026pah_ame}. In this work, we use these improved PAH maps to re-evaluate the spatial correlation between AME and PAHs.

We also address another observational challenge: both PAHs and AME are strongly correlated with large-grain thermal dust. Therefore, a strong pairwise correlation could simply be driven by common column-density structure rather than a physical link. We investigate this using a principal component analysis (PCA) of multi-frequency intensity maps in the radio and microwave range. Because thermal dust dominates emission in this regime, it is captured by the first principal component, and by mathematical construction of the PCA, the remaining components are orthogonal and thus dust-uncorrelated. From these, we isolate a principal component with a significant AME contribution to cross-correlate with PAH templates. A major advantage of this approach is that PCA is a blind method, i.e., we do not impose any prior spatial or spectral shapes on AME emission. 

While PCA has previously provided compact empirical descriptions of the Galactic radio, microwave, and infrared sky \citep{zheng2017gsm}, an explicit AME component had not previously been isolated. To find the AME emission, we introduce a parametric-to-PCA framework that allows us to compare the results from the PCA to a model, as described in Section \ref{subsec:me_basis}. By applying this framework to multi-frequency maps from Haslam, \wmap, and \planck, we identify the specific principal components that carry a dominant AME signal.

This paper is organized as follows. Section~\ref{sec:methodology} presents our PCA and parametric-to-PCA framework. Section~\ref{sec:data} describes the data used in the analysis. Section~\ref{sec:results} presents the PCA results and their correlations with different tracers. In Section~\ref{sec:dense_molecular_clouds}, we study the correlation between AME, thermal dust, and PAHs in dense molecular sources. Section~\ref{sec:haze} examines the relationship between AME and the microwave haze. Finally, Section~\ref{sec:discussion} summarizes the main conclusions of this work.

\section{Methodology} \label{sec:methodology}
In this section, we detail the PCA methodology applied to our multi-frequency sky maps (Section \ref{subsec:pca_svd}), and introduce the parametric-to-PCA framework used to connect the principal components to physical emission mechanisms (Section \ref{subsec:parametric_to_pca}). Furthermore, we describe an extension to the parametric-to-PCA framework to capture spatially varying spectral behavior (Section \ref{subsec:me_basis}), and a noise-weighting scheme for the PCA to enhance the sensitivity to sub-dominant signals such as AME (Section \ref{subsec:weighted_pca}).

\subsection{Principal Component Analysis and SVD}
\label{subsec:pca_svd}

PCA is a dimensionality reduction technique that linearly transforms data into a new coordinate system, isolating the orthogonal directions, principal components (PCs), that capture the maximum variance. In this work, we apply PCA to a collection of multi-frequency sky maps to extract a reduced set of $N_c$ orthogonal PCs that dominate the observed sky emission. These components do not represent individual physical sources, but they are weighted linear combinations of the emission from true physical components.

As is common for the implementation of PCA, due to storage and accuracy considerations, we exploit the relationship between PCA and Singular Value Decomposition (SVD) in finding the PCs from the dataset. Let $D$ be the $N_{\nu} \times N_{\rm pix}$ data matrix, where the maps (rows) are expressed in common intensity units and share a common angular resolution. We decompose the transposed data matrix $D^T$ using SVD:
\begin{equation}
    D^T = U\Sigma V^{\mathsf T},
    \label{eq:pca_svd}
\end{equation}
where $U$ ($N_{\rm pix} \times N_{\rm pix}$) is an orthogonal matrix of left singular vectors representing the spatial modes, $V$ ($N_{\nu} \times N_{\nu}$) is an orthogonal matrix of right singular vectors representing the spectral modes, and $\Sigma$ ($N_{\rm pix} \times N_{\nu}$) is a rectangular diagonal matrix of non-negative singular values $s_i$, ordered from largest to smallest. The columns of $V$ are the spectral eigenvectors, which act as the spectral energy distributions (SEDs) of the PCs. It is worth noting that there is a fundamental difference between the assumed SED of a physical component, e.g., a power-law for synchrotron, and a PCA eigenvector. A physical SED has a shape set by an emmission or scattering mechanism, and can change sign when it describes a change relative to a background or a correction to another SED. In PCA eigenvectors, the sign changes are imposed by orthogonality rather than physical reasoning.

To reduce the dimensionality of the problem, we truncate this decomposition to a maximum number of components, $N_c \leq N_{\nu}$, that are sufficient to explain the data $D$. This yields an orthonormal spectral basis $S$ ($N_c \times N_{\nu}$), consisting of the first $N_c$ rows of $V^{\mathsf T}$. The spatial amplitudes of these PCs are stored in the $N_{\rm pix} \times N_c$ matrix $M$, which can be obtained by solving the linear system:
\begin{equation}
    D^T = MS \,.
    \label{eq:pca_comp}
\end{equation}
Note that PCA eigenvectors are subject to an arbitrary sign ambiguity, i.e., multiplying both a spatial map in $M$ and its corresponding spectral eigenvector in $S$ by $-1$ leaves the data reconstruction (equation \ref{eq:pca_comp}) unchanged.

However, the standard PCA framework presents several limitations for our specific scientific goals:
\begin{enumerate}
    \item \textbf{Physical Interpretation:} Because the PCs are determined by mutual orthogonality rather than physical origin, it is difficult to assess which physical emission mechanisms contribute to which PC. To identify the physical nature of the components, we develop a parametric-to-PCA transformation framework in Section \ref{subsec:parametric_to_pca}.
    \item \textbf{Spatial Variability of SEDs:} The spectral eigenvectors in $S$ assume that the underlying physical SEDs are uniform and spatially invariant. In reality, astrophysical foregrounds exhibit spatially varying spectral properties across the sky. To address this without applying PCA independently on small sky regions, we extend our parametric model using a moment expansion technique \citep[e.g.,][]{chluba2017moments}, detailed in Section \ref{subsec:me_basis}.
    \item \textbf{Sensitivity to Sub-dominant Signals:} Standard SVD (Equation \ref{eq:pca_svd}) prioritizes components with the largest absolute variance. In raw intensity maps, this variance is heavily dominated by low-frequency synchrotron (e.g., the Haslam 408 MHz map) and high-frequency thermal dust (e.g., \planck\ HFI data). Because we are targeting AME, we need to account for the varying sensitivity of the multi-frequency data that enhances the intermediate channels from \planck. Thus, we introduce a noise-weighting scheme in Section \ref{subsec:weighted_pca}.
\end{enumerate}

\subsection{Parametric-to-PCA Framework}\label{subsec:parametric_to_pca}

Because the PCs in $M$ are determined by their mutual orthogonality as opposed to physical origin, they do not directly correspond to physical phenomena such as AME. To identify the physical nature of each PC, we compare our recovered components to a parametric physical model of the sky emission:
\begin{equation}
    D = AX+\epsilon,
    \label{eq:physical_mixing_model}
\end{equation}
where $A$ ($N_{\nu}\times N_b$) is the mixing matrix of spectral basis vectors (i.e., the SEDs of the true physical components), $X$ is an $N_b\times N_{\rm pix}$ matrix of physical amplitude maps, and $\epsilon$ contains instrumental noise and emission not included in the model. The number of modeled components $N_b$ does not need to be equal the number of retained PCA modes $N_c$, but we set $N_b = N_c$ to facilitate a direct comparison between the two sets. 
 
To perform a consistent comparison, the physical model must be evaluated in a basis similar to our PCA results. Because our PCA spectral basis $S$ is orthonormal, we perform a $QR$-decomposition on the physical mixing matrix $A$:
\begin{equation}
	A = QR \, ,
\end{equation}
where $Q$ ($N_{\nu}\times N_{c}$) provides an orthonormal basis for the physical SEDs, and $R$ ($N_{c}\times N_{c}$) is an upper-triangular matrix that mixes the physical amplitude maps $X$ into a new set of maps $Y = RX$ corresponding to the orthonormal $Q$ SEDs.

\begin{figure}[t]
    \plotone{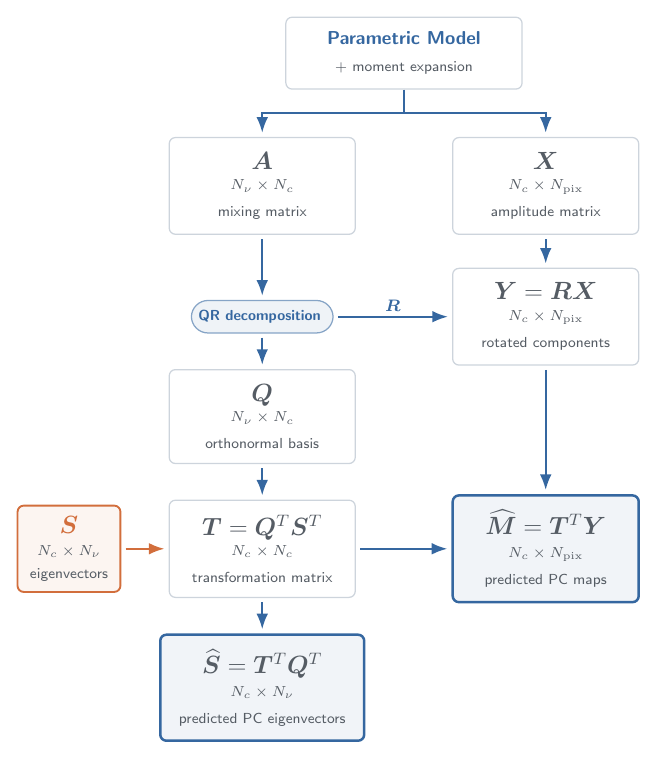}
    \caption{Diagram of the parametric-to-PCA basis transformation pipeline.}
    \label{fig:pca_me_basis_scheme}
\end{figure}

If the model from Equation \ref{eq:physical_mixing_model} is a good approximation of the data, the bases $Q$ and $S$ should span the same parameter space, related by a transformation matrix $T = Q^TS^T$ ($N_c \times N_c$). Setting the PCA data model equal to the physical data model (ignoring noise), we can derive the predicted spatial amplitudes $\widehat{M}$ ($N_c \times N_{\rm pix}$) in the PCA space:
\begin{align}
	(MS)^T &= AX \, \nonumber \\
	S^TM^T &= QRX = QY \, \nonumber \\
	\widehat{M} \equiv M^T &= SQY = T^TY \,.
    \label{eq:predicted_M}
\end{align}
Similarly, the predicted spectral eigenvector basis $\widehat{S}$ ($N_{c}\times N_{\nu}$) is given by:
\begin{equation}
	\widehat{S} = T^TQ^T \,.
    \label{eq:predicted_S}
\end{equation}
Figure \ref{fig:pca_me_basis_scheme} shows a diagram of the steps used to compute the predicted model components $\widehat{M}$ and $\widehat{S}$.

\begin{deluxetable*}{lllc}
\tablecaption{Summary of Parametric Models Used for Different Components. \label{tab:emission_models}}
\tablehead{
    \colhead{Emission Component} & 
    \colhead{Model} & 
    \colhead{Description} & 
    \colhead{Reference}
}
\startdata
Thermal Dust & \texttt{1MBBsv}  & 1 spatially varying MBB  & \citet{planck2016diffuse_components} \\
             & \texttt{4MBBu}   & 4 uniform MBBs   & \citet{sullivan2026cg2dust} \\
             &         &                                                       & \citet{gjerlow2026arXivcg2dust} \\
Synchrotron  & \texttt{s} & GALPROP + \planck\ $\nu$-shift                       &  \citet{planck2016diffuse_components}\\
Free--Free   & \texttt{ff} & Power-law                                             & \citet{Thorne2017pysm} \\
AME          & \texttt{a1}, \texttt{a2} & 2 spinning-dust components                            & \citet{planck2016diffuse_components} \\
tSZ          & \texttt{tsZ} & tSZ spectral model                        & \citet{chandran2026ytsz} \\
CMB       & \texttt{c,T} & CMB anisotropies $T_{\rm CMB} \left.\partial B_{\nu}(T)/\partial T\right|_{T_{\rm CMB}}$ & \citet{planck2016cmb} \\
\enddata
\tablecomments{MBB = Modified Blackbody; tSZ = thermal Sunyaev-Zel'dovich effect. }
\end{deluxetable*}

\subsection{Moment Expansion for Spatially Varying SEDs}\label{subsec:me_basis}

Spatial variations of the physical spectral parameters introduce additional spectral degrees of freedom. We model these variations by Taylor expanding each physical SED, $S_\nu[\boldsymbol{\theta}(p)]$, around a set of reference spectral parameters $\hat{\boldsymbol{\theta}}$ for each pixel $p$ \citep{chluba2017moments}:
\begin{align}
    X(p)S_{\nu}[\boldsymbol\theta(p)]
    \simeq{}&X(p)\left[S_{\nu}(\hat{\boldsymbol\theta})
       +\sum_i\Delta\theta_i(p)\,\partial_i S_{\nu}\right.
       \nonumber\\
       &\left.\quad+\frac{1}{2}\sum_{i,j}
         \Delta\theta_i(p)\Delta\theta_j(p)\,
         \partial_i\partial_j S_{\nu}+\cdots\right],
    \label{eq:taylor_expansion}
\end{align}
where $X(p)$ is the emission amplitude in pixel $p$, $\Delta\boldsymbol\theta(p)=\boldsymbol\theta(p)-\hat{\boldsymbol\theta}$, and all derivatives are evaluated at $\hat{\boldsymbol\theta}$. This expansion transforms the  spatial variations of the spectral parameters into a linear combination of additional components. Let $\boldsymbol\alpha=(\alpha_1,\ldots,\alpha_q)$ represent the derivative orders for a given moment. The SED for a specific moment $\boldsymbol{\alpha}$ is given by
\begin{equation}
    A_{\nu,\boldsymbol\alpha}
       =\left.\partial_{\boldsymbol\theta}^{\boldsymbol\alpha}
                         S_{\nu}\right|_{\boldsymbol\theta_0},
    \label{eq:moment_basis_seds}
\end{equation}
and the corresponding amplitude of this moment in pixel $p$ is defined as
\begin{equation}
    X_{\boldsymbol\alpha}(p)
       =\frac{X(p)}{\boldsymbol\alpha!}
                     \prod_i[\Delta\theta_i(p)]^{\alpha_i},
    \label{eq:moment_basis_amplitudes}
\end{equation}
where $\boldsymbol\alpha!=\prod_i\alpha_i!$. Effectively, each moment SED expands the basis of the parametric model (equation~\ref{eq:physical_mixing_model}) by acting as an additional column in the mixing matrix $\mathbf{A}$, while the corresponding amplitude map $X_{\boldsymbol\alpha}$ acts as a new row in the amplitude matrix $\mathbf{X}$. We validate this moment expansion approach in Appendix~\ref{sec:appendix_pca_me_example} using simulated maps of synchrotron and thermal dust emission with spatially varying parameters. We demonstrate that modeling spatial variations through these additional moment components allows the predicted spatial amplitudes, $\widehat{M}$, to accurately characterize the recovered PCA components, $M$. 

Table~\ref{tab:emission_models} summarizes the parametric models considered for the different physical emissions. We consider two alternative models for the thermal dust emission: \texttt{1MBBsv}, which consists of a single MBB with spatially varying parameters represented by its moment expansion; and \texttt{4MBBu}, which consists of four components with spatially uniform SEDs. The latter components correspond to the cold, hot, nearby, and H$\alpha$-correlated dust populations of the COSMOGLOBE model \citep{sullivan2026cg2dust,gjerlow2026arXivcg2dust}. The power-law model for free--free emission is a standard approximation over our analyzed frequency range \citep{Thorne2017pysm}. 

Although the CMB is statistically uncorrelated with Galactic foreground emissions, chance spatial correlations can occur. Therefore, we retain the CMB as an explicit component in our physical model. Its spectral signature is given by the blackbody temperature derivative, $\left.\partial B_{\nu}(T)/\partial T\right|_{T_{\rm CMB}}$, multiplied by the temperature-anisotropy map, and expressed in the input map units.
\subsection{Noise-Weighted PCA}\label{subsec:weighted_pca}

To ensure the PCA results are not entirely dominated by the channels with the highest absolute variance, we normalize the data maps by their noise uncertainties $\sigma$ before decomposition. In this weighted framework, the variance maximized by the PCA is the signal-to-noise ratio of the data instead of the highest raw intensity. We consider two weighting schemes: uniform weighting (one scalar per frequency channel) and anisotropic weighting (pixel-varying noise per channel). 

If we apply uniform weights across each map, let $\omega = 1/\sigma$ be an $N_\nu$-length vector of weights, and let $W = \mathrm{diag}(\omega)$ be the diagonal weight matrix. The normalized data is:
\begin{equation}
	\widetilde{D} = W D \,.
\end{equation}
Applying SVD to the normalized data yields $\widetilde{D}^T = \widetilde{M} \widetilde{S}$, where the spectral basis $\widetilde{S}$ is strictly orthonormal. Note that if we were to scale the resulting eigenvectors back to the original intensity units, the new basis would generally lose its Euclidean orthogonality.  

We can map the physical model into the weighted data $\widetilde{D}$ as follows:
\begin{equation}
    \widetilde{D} = WD = WAX = \widetilde{A}X  \,.
\end{equation}
In this case, we can predict the spatial amplitudes and spectral basis of the physical model by using Equations \ref{eq:predicted_M} and \ref{eq:predicted_S}, simply by applying the $QR$-decomposition to the weighted mixing matrix $\widetilde{A}$ instead of $A$.

In the case of anisotropic (pixel-varying) weights, the weight matrix $W$ has dimensions $N_\nu \times N_{\rm pix}$, and the normalization relies on the element-wise Hadamard product ($\odot$):
\begin{equation}
	\widetilde{D} = W \odot D \,.
\end{equation}
Following the same logic as above, the normalized data can be expressed as:
\begin{equation}
    \widetilde{D} = W \odot (AX)  \,,
\end{equation}
and the expected spatial components take the form:
\begin{align}
    (\widetilde{M} \widetilde{S})^T &= W \odot (AX)  \nonumber \\
    \widehat{M} \equiv \widetilde{M}^T &= \widetilde{S} \left[W \odot (AX)\right]  \,.
\end{align}
In this scenario, we cannot directly compare the spectral eigenvector basis $\widetilde{S}$ with one derived from the physical model, because the pixel-dependent weighting effectively creates spatially varying SEDs across the sky. 

While anisotropic weighting can account for variations in scanning strategy, we find that uniform weighting is enough to prevent the microwave middle channels from being overpowered by the dust and synchrotron extremes. Therefore, in this work, we adopt the uniform weighting scheme, which successfully recovers the AME signal without injecting complex, pixel-dependent noise structures into the PCA decomposition. 

The framework discussed above is fully implemented in the open-source Python package \texttt{pca-healpix}\footnote{\url{https://github.com/edelahoz/pca_healpix}.}. The library is designed to handle the two core components of this analysis: (1) applying PCA to multifrequency data, and (2) the linear algebra pipeline required to project parametric physical models into empirical PCA space.

\section{Data}\label{sec:data}
Our analysis utilizes 15 full-sky intensity maps spanning from 408\,MHz to 857\,GHz. Specifically, we use the destriped and source-subtracted 408\,MHz map from the Haslam survey \citep{haslam1982survey, remazeilles2015haslam}, the final nine-year \wmap\ release \citep{bennett2013wmap9}, and the \planck\ PR3 maps \citep{planck2020lfi_maps, planck2020hfi_maps}. This combined dataset contains the five \wmap\ bands (centered at approximately 23, 33, 41, 61, and 94\,GHz) and the nine \planck\ channels (30, 44, 70, 100, 143, 217, 353, 545, and 857\,GHz).

\begin{figure*}[t]
\centering
\includegraphics[width=\linewidth,trim={0.1cm 0.1cm 0.1cm 0.1cm},clip]{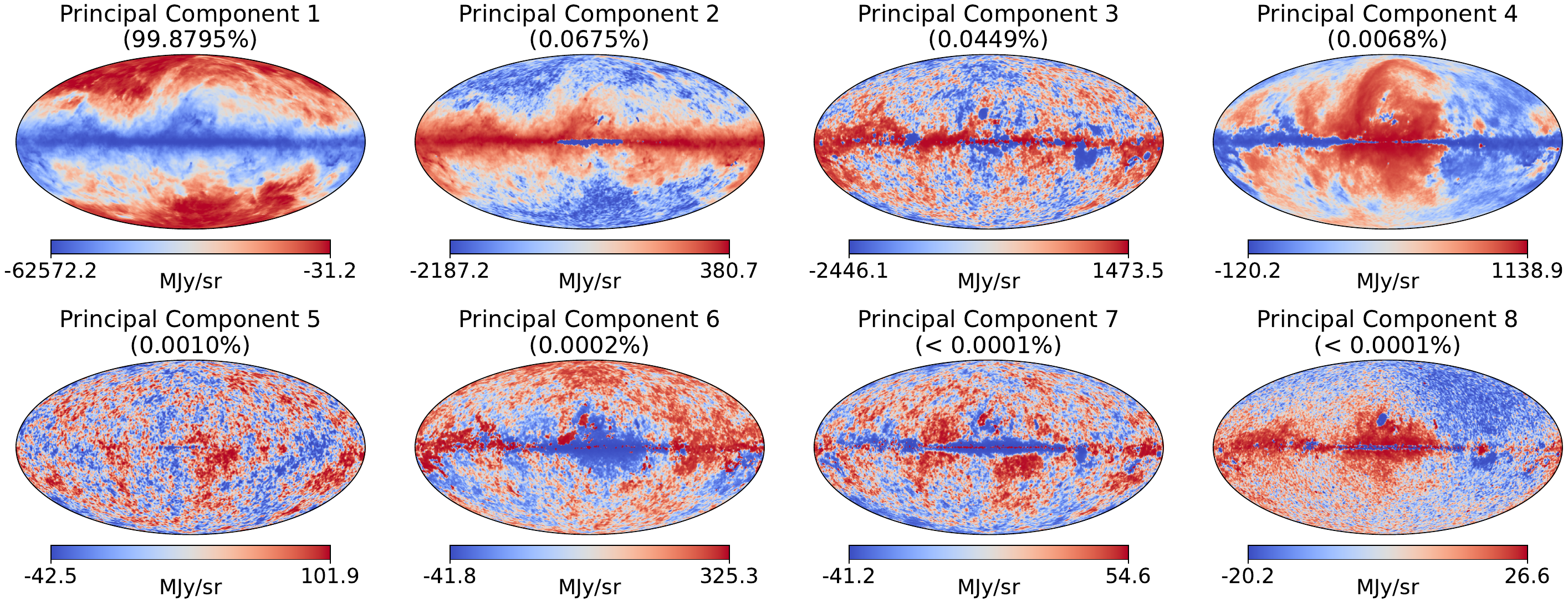}
\caption{Principal components ($\widetilde{M}$) obtained from the Haslam+\wmap+\planck\ analysis when molecular lines are removed. The percentage of variance explained by each component is shown at the top of the map. The color scale is normalized using histogram equalization to enhance the visual contrast.}
\label{fig:pca_comp_hwp}
\end{figure*}

To prepare the maps for joint analysis, we convert all data to units of MJy/sr and downgrade them to a HEALPix grid \citep{gorski2005healpix} with $N_{\rm side}=128$. We then smooth the maps to a common Gaussian beam with a $1^{\circ}$ full width at half maximum (FWHM). The smoothing and downgrading are performed in harmonic space to properly account for the native beam and pixel window functions of each dataset. We adopt this resolution as it is the highest at which the PCA retains sufficient signal-to-noise to recover subdominant microwave emission.

We considered performing our PCA analysis both with and without the removal of molecular line emission from our dataset, ultimately choosing the former. Therefore, before downgrading to a common resolution, we subtract line-emission templates from the affected channels. We correct the \planck\ 100, 217, and 353\,GHz maps for CO emission using the improved $J=1\rightarrow0$, $2\rightarrow1$, and $3\rightarrow2$ maps of \citet{ghosh2024co}, respectively. We also subtract the \planck\ Commander 94/100\,GHz line-emission component from the \wmap\ W band and \planck\ 100\,GHz maps \citep{planck2016diffuse_components}.

We apply no zero-level corrections to the maps. In Appendix~\ref{sec:appendix_zero_levels}, we demonstrate that while residual monopoles and dipoles are present in the PCs when we do not correct for them, they have no impact on the spatial correlation analysis we perform.

For the frequency weighting described in Section~\ref{subsec:weighted_pca}, we construct an instrumental rms map $\sigma_{\nu}(p)$ for each channel. To correctly propagate the noise statistics, all spatial smoothing and downgrading operations are applied to the instrumental variance maps rather than the standard deviations. At the native map resolution, the \wmap\ variance maps are calculated as $V_{\nu}(p)=\sigma_{0,\nu}^2/N_{{\rm obs},\nu}(p)$, where $\sigma_{0,\nu}$ is the band-dependent noise per observation and $N_{{\rm obs},\nu}(p)$ is the effective observation count supplied with the map \citep{bennett2013wmap9}. For \planck, we use the provided intensity-variance field, $V_{II,\nu}(p)$ \citep{planck2020lfi_maps,planck2020hfi_maps}. Because the variance of data smoothed by a Gaussian beam is convolved with the square of the beam profile in real space, we smooth these variance maps using an effective FWHM of $1^{\circ}/\sqrt{2}$. When subsequently downgrading to $N_{\rm side}=128$, the variance is scaled inversely by the number of high-resolution sub-pixels to account for the spatial averaging. The final rms fields are then computed as the square root of these processed variance maps, $\sigma_{\nu}(p) = \sqrt{V_{\nu}(p)}$. For Haslam, we adopt a spatially uniform prescription $\sigma_{408}=C_{408}/\theta_{\rm pix}$, with $C_{408}=1.1\,{\rm K}_{\rm RJ}\,\mathrm{deg}$ and $\theta_{\rm pix}=\sqrt{\Omega_{\rm pix}}$ expressed in degrees, where $\Omega_{\rm pix}=4\pi/(12N_{\rm side}^2)$ is the pixel solid angle.

%For the frequency weighting described in Section~\ref{subsec:weighted_pca}, we construct an instrumental rms map $\sigma_{\nu}(p)$ for each channel. At the native map resolution, the \wmap\ estimates are calculated as $\sigma_{\nu}(p)=\sigma_{0,\nu}/\sqrt{N_{{\rm obs},\nu}(p)}$, where $\sigma_{0,\nu}$ is the band-dependent noise per observation and $N_{{\rm obs},\nu}(p)$ is the effective observation count supplied with the map \citep{bennett2013wmap9}. For \planck, we take the square root of the intensity-variance field, $\sigma_{\nu}(p)=\sqrt{V_{II,\nu}(p)}$ \citep{planck2020lfi_maps,planck2020hfi_maps}. These rms fields are smoothed and downgraded to the resolution as the data. For Haslam, we adopt a spatially uniform prescription $\sigma_{408}=C_{408}/\theta_{\rm pix}$, with $C_{408}=1.1\,{\rm K}_{\rm RJ}\,\mathrm{deg}$ and $\theta_{\rm pix}=\sqrt{\Omega_{\rm pix}}$ expressed in degrees, where $\Omega_{\rm pix}=4\pi/(12N_{\rm side}^2)$ is the pixel solid angle.

All uncertainty estimates are converted to MJy/sr using the same channel-frequency unit conversions as the intensity maps. We then calculate the overall uncertainty per map as follows:
\begin{equation}
    \sigma_{\nu}=\operatorname{median}_{p}\left[\sigma_{\nu}(p)\right],
    \qquad \omega_{\nu}=\sigma_{\nu}^{-1}.
    \label{eq:data_uniform_weights}
\end{equation}
These spatially uniform weights set the relative channel normalization. They do not represent the full noise covariance of the processed maps.

\section{PCA Results} \label{sec:results}

\begin{figure*}[t]
\plotone{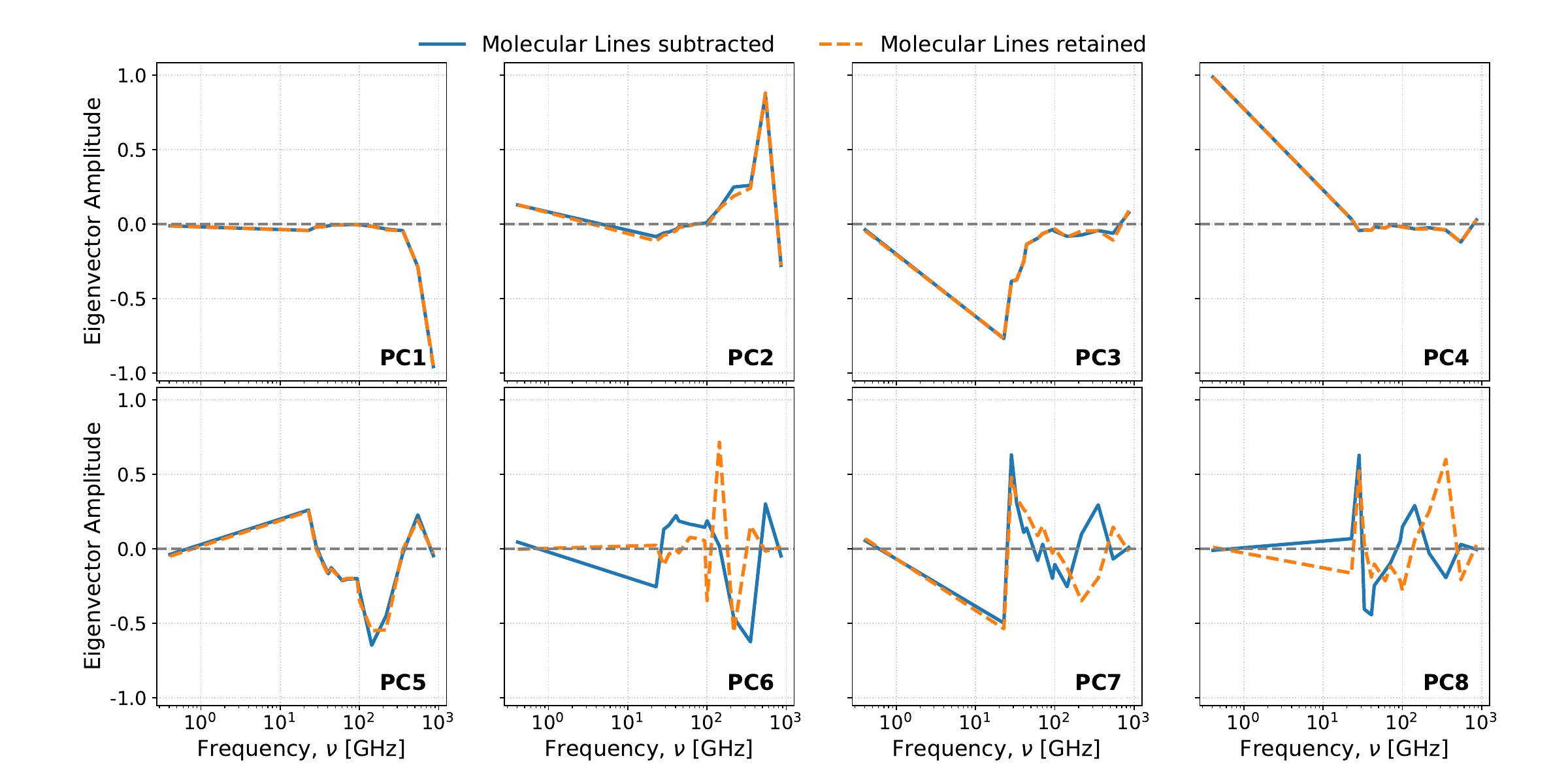}
\caption{Eigenvectors $\widetilde{S}$ obtained from the PCA analysis applied to Haslam+\wmap+\planck\ when molecular lines are removed (solid blue lines) versus when they are not accounted for (dashed orange lines).}
\label{fig:eigenvectors_mol_lines_vs_no}
\end{figure*}

In this section, we present the main results from the PCA applied to the combined Haslam, \wmap, and \planck\ data. Figure \ref{fig:pca_comp_hwp} shows the spatial PCs ($\widetilde{M}$) derived from the line-subtracted data. Figure \ref{fig:eigenvectors_mol_lines_vs_no} presents the corresponding spectral eigenvectors ($\widetilde{S}$), both with (solid blue) and without (dashed orange) the molecular line emissions removed from the data. We find the following physical emissions in the PCs:

\begin{itemize}
	\item \textbf{PC1 (Thermal Dust):} Most of the first PC information comes from thermal dust emission which is expected given \planck's sensitivity and dust dominance at high-frequencies. Spatially, the PC1 map shows a high correlation with thermal dust emission, as can be observed in Figure \ref{fig:pca_comp_hwp}, and spectrally, see Figure \ref{fig:eigenvectors_mol_lines_vs_no}, the amplitude of the eigenvector is driven by the highest frequency bands. 
    
	\item \textbf{PC2 (Thermal Dust $1^{\rm st}$-order moment):} The second component also presents thermal dust characteristics. Because the true thermal dust SED and spatial distribution are too complex to be captured by a single component, the PCA requires additional degrees of freedom. By construction, its eigenvector is orthogonal to the first, yet most of its statistical weight comes from the second high-frequency band (\planck\ 545\,GHz).
    
	\item \textbf{PC3 (Free-Free Emission):} This PC contains significant information coming from free-free emission. Spectrally, much of the information comes from intermediate frequencies where free-free emission is more dominant than synchrotron or dust. Spatially, the emission is clearly concentrated along the Galactic plane. However, at high-latitudes this component resembles the CMB (compare to PC5), indicating that our CMB is not fully uncorrelated to the foregrounds and partially leaks into other components\footnote{The CMB is uncorrelated from foreground emission as an emsemble. For individual realizations there can be chance correlations, like in this case.}.
    
	\item \textbf{PC4 (Synchrotron):} The main physical emission in this  component is synchrotron emission. This is spatially evident from the prominent North Polar Spur structure, and spectrally confirmed by the eigenvector, which shows that most of the information is driven by the 408\,MHz Haslam map.
    
	\item \textbf{PC5 (CMB):} The fifth component is heavily dominated by CMB emission and shows a high spatial correlation with the SMICA map, see Section \ref{sec:xcorr_other_tracers}. Because PCA enforces orthogonality, this eigenvector isolates the part of the CMB SED, i.e., the temperature derivative ($\frac{\partial B_\nu}{\partial T}$), that is mathematically orthogonal to a Planck-like function ($B_\nu$)\footnote{Thermal dust emission is conventionally described by a MBB spectrum: a Planck function modified by a power law that accounts for the dust emissivity.}. This theoretical orthogonal signature is characterized by a negative trough around 100--150\,GHz, a zero-crossing near 200\,GHz, and a positive peak near 300\,GHz, which is similar to the fifth eigenvector\footnote{The eigenvector shows the inverted behavior since the sign could be absorbed by the PC amplitude map.}.

\begin{figure*}[t!]
\plotone{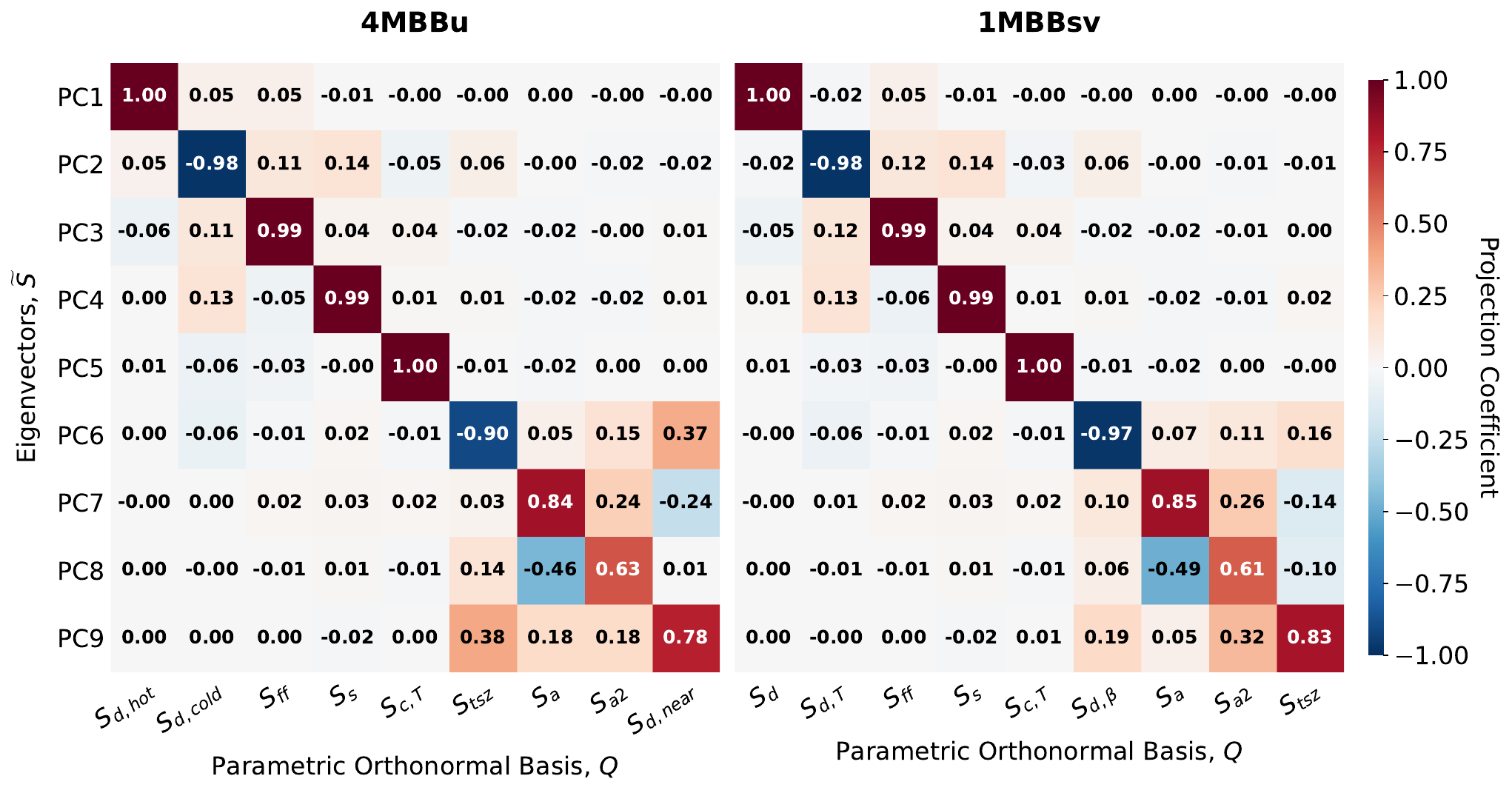}
\caption{Transformation matrix $T$ comparing the PCA eigenvector basis to the orthornomalized physical model basis when using the \texttt{4MBBu} model (left) and the \texttt{1MBBsv} model (right) for thermal dust. The $x$-axis annotations show the orthonormalized physical SEDs ($Q$ basis) corresponding to the models defined in Table \ref{tab:emission_models}. The dust components are a hot ($S_{d,hot}$), cold ($S_{d,cold}$), and nearby ($S_{d,near}$) dust component for \texttt{4MBBu}; and a primary MBB ($S_d$) with its first-order temperature ($S_{d,T}$) and spectral index ($S_{d,\beta}$) moments for \texttt{1MBBsv}. }
\label{fig:transformation_matrix_comp}
\end{figure*}
    
	\item \textbf{PC6, PC7, and PC8:} The main physical drivers of these components are less clear visually. Spatially, we observe a clear dipole pattern in the PC8. This is expected as in Appendix \ref{sec:appendix_zero_levels} we show that not accounting for spurious monopoles and dipoles before PCA leads to monopole and dipole residuals in the PC components. Appendix \ref{sec:appendix_zero_levels} also shows that these large scale residuals do not affect our correlation analysis.

    Spectrally, the impact of molecular line emission subtraction becomes apparent for these higher order PCs. When molecular lines are retained in the maps (Figure \ref{fig:eigenvectors_mol_lines_vs_no}, dashed orange lines), the eigenvector exhibits a spiky spectrum in the PC6 case, with peaks closely aligning with known molecular line transition frequencies. Because these spectral peaks disappear when the lines are properly subtracted prior to the PCA (solid blue lines), we expect any remaining molecular line residuals to be relegated to lower-variance PCs. Thus, in the following we use the line-removed data in our analysis. In the latter case, the PC6 and PC7 eigenvectors draw significant information from the 20--60\,GHz range, where AME typically dominates.
\end{itemize}

To identify the physical components that lack a clear interpretation from $\widetilde{M}$, and $\widetilde{S}$, we compare them to the predicted $\widehat{M}$ and $\widehat{S}$ derived from the parametric-to-PCA framework introduced in Section \ref{subsec:me_basis}. In Section \ref{sec:pca_results}, we present this comparison and identify the PC that contains AME. Once the AME-dominated component is identified, we cross-correlate it and the other PCs with various physical tracers in Section \ref{sec:xcorr_tracers}.

\subsection{Comparison to Physical Models} \label{sec:pca_results}

We now generate the predicted PCs $\widehat{M}$ and spectral basis $\widehat{S}$ (equations \ref{eq:predicted_M} and \ref{eq:predicted_S}) for two different physical models, where the main difference is the assumed thermal dust model. In the first case, we use the \texttt{1MBBsv} model, which includes additional dust-like components via higher-order moment expansions. In the second case, we use the \texttt{4MBBu} model, where the dust SEDs are described by three spatially uniform MBB templates plus an extinction component modeled as an MBB. 

The physical and moment expansion SEDs included in the mixing matrix $\widetilde{A}$ are summarized in Table \ref{tab:emission_models}. Both models share the following basis vectors: free-free ($S_{\rm ff}$), synchrotron ($S_s$), thermal SZ ($S_{\rm tsz}$), CMB anisotropies ($S_{c,T}$), and two \planck\ spinning dust populations ($S_a$, $S_{a2}$). However, the thermal dust vectors differ between the two models: the \texttt{4MBBu} model includes hot ($S_{d,hot}$), cold ($S_{d,cold}$), and nearby ($S_{d,near}$) dust populations, while the \texttt{1MBBsv} model incorporates a single MBB SED ($S_d$) alongside its Taylor-expanded moments with respect to temperature ($S_{d,T}$) and spectral index ($S_{d,\beta}$).

Figure \ref{fig:transformation_matrix_comp} shows the transformation matrix $T$ for both models. As mentioned previously, if the physical model is a good representation of the data, the orthonormal basis $Q$ should span the same subspace as the PCA basis $\widetilde{S}$, and and the absolute value of the matrix, $|T|$, should approximate the identity matrix $I$\footnote{Notice that the values could be negative since a sign flip can be absorbed by the corresponding PC map.}. Because the $QR$-decomposition depends on the order of the components in the mixing matrix, we chose an order that yields a $|T|$ closest to the identity. It is important to remember that the $QR$-decomposition mixes earlier components into later ones, meaning a given predicted PC does not solely represent a single physical emission mechanism.

\begin{figure*}[t]
\plotone{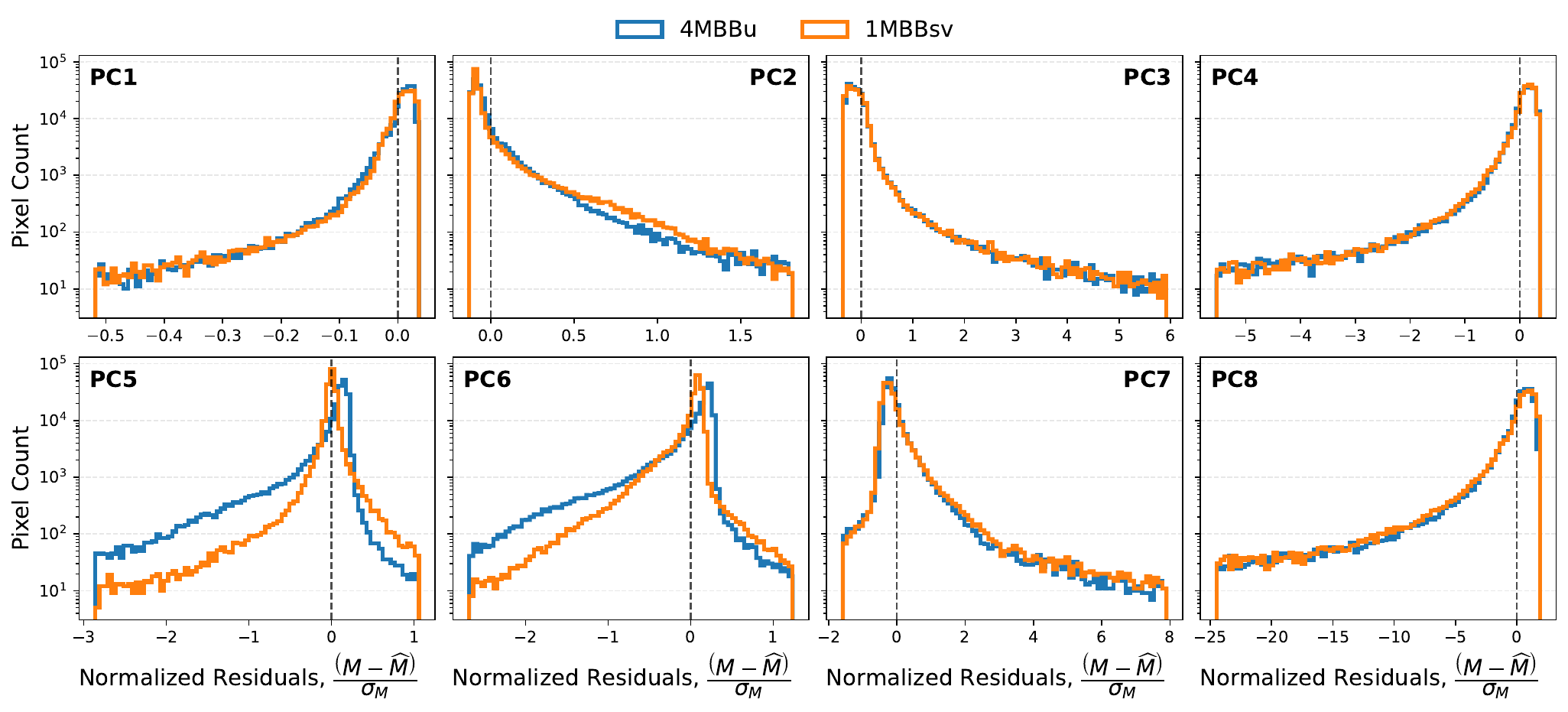}
\caption{Normalized residual histograms of the true minus predicted PCA components ($\widetilde{M}-\widehat{M}$), divided by the standard deviation of the corresponding PC map from the Haslam+\wmap+\planck\ analysis.}
\label{fig:norm_res_histograms_pca_comp}
\end{figure*}

As expected from our visual inspection of Figures \ref{fig:pca_comp_hwp} and \ref{fig:eigenvectors_mol_lines_vs_no}, the first two PCs are dust-dominated. In the \texttt{4MBBu} model, these correspond to the hot and cold dust components, while in the \texttt{1MBBsv} model, they correspond to the MBB SED and its first-order moment with respect to the dust temperature. PC3 and PC4 strongly correlate with free-free and synchrotron emission, respectively, while PC5 correlates significantly with CMB emission.

Notably, we find that PC6 and PC9 also contain dust-like SEDs, and are correlated between themselves around a 40\% in the \texttt{4MBBu} case and 20\% in the \texttt{1MBBsv} case. In the \texttt{4MBBu} model, the sixth component correlates well with either tSZ effect or the ``nearby'' dust component. On the other hand, in the \texttt{1MBBsv} model, it is better explained by the first-order moment of dust with respect to the spectral index ($\beta$) and the tSZ effect. This improved correlation occurs because the higher order moments from the MBB have a different spectral shape than a standard MBB, allowing it to capture more complex information. 

\begin{figure*}[t]
\plotone{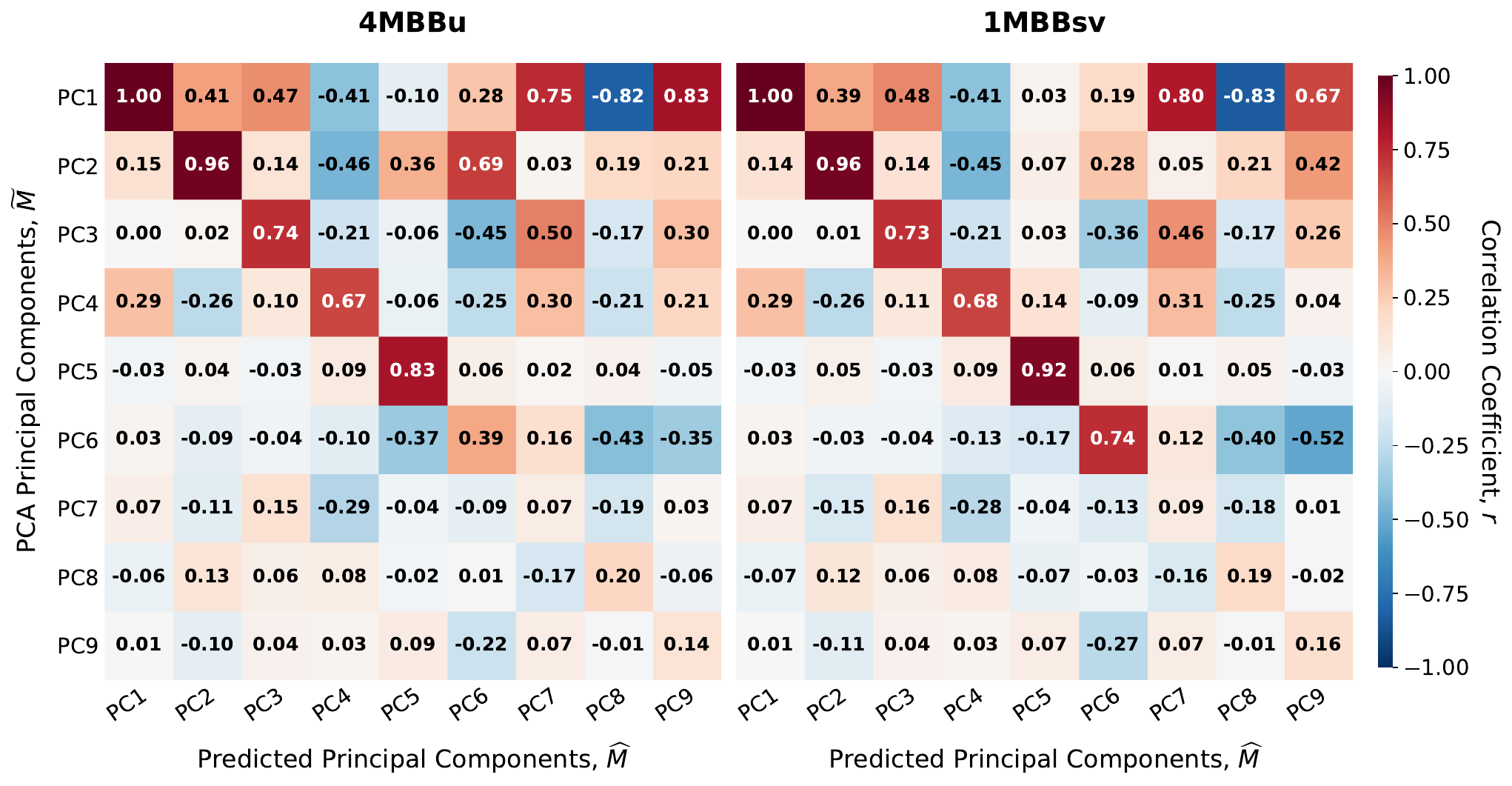}
\caption{Correlation between PCA PCs $\widetilde{M}$ and predicted $\widehat{M}$ components for the \texttt{4MBBu} (left) and \texttt{1MBBsv} (right) models. PCA results are obtained from the Haslam+\wmap+\planck\ dataset with molecular lines removed.}
\label{fig:corr_basis_comp_predicted_M}
\end{figure*}

\begin{figure*}[t]
\centering
\includegraphics[width=\linewidth,trim={.2cm .1cm .1cm .1cm},clip]{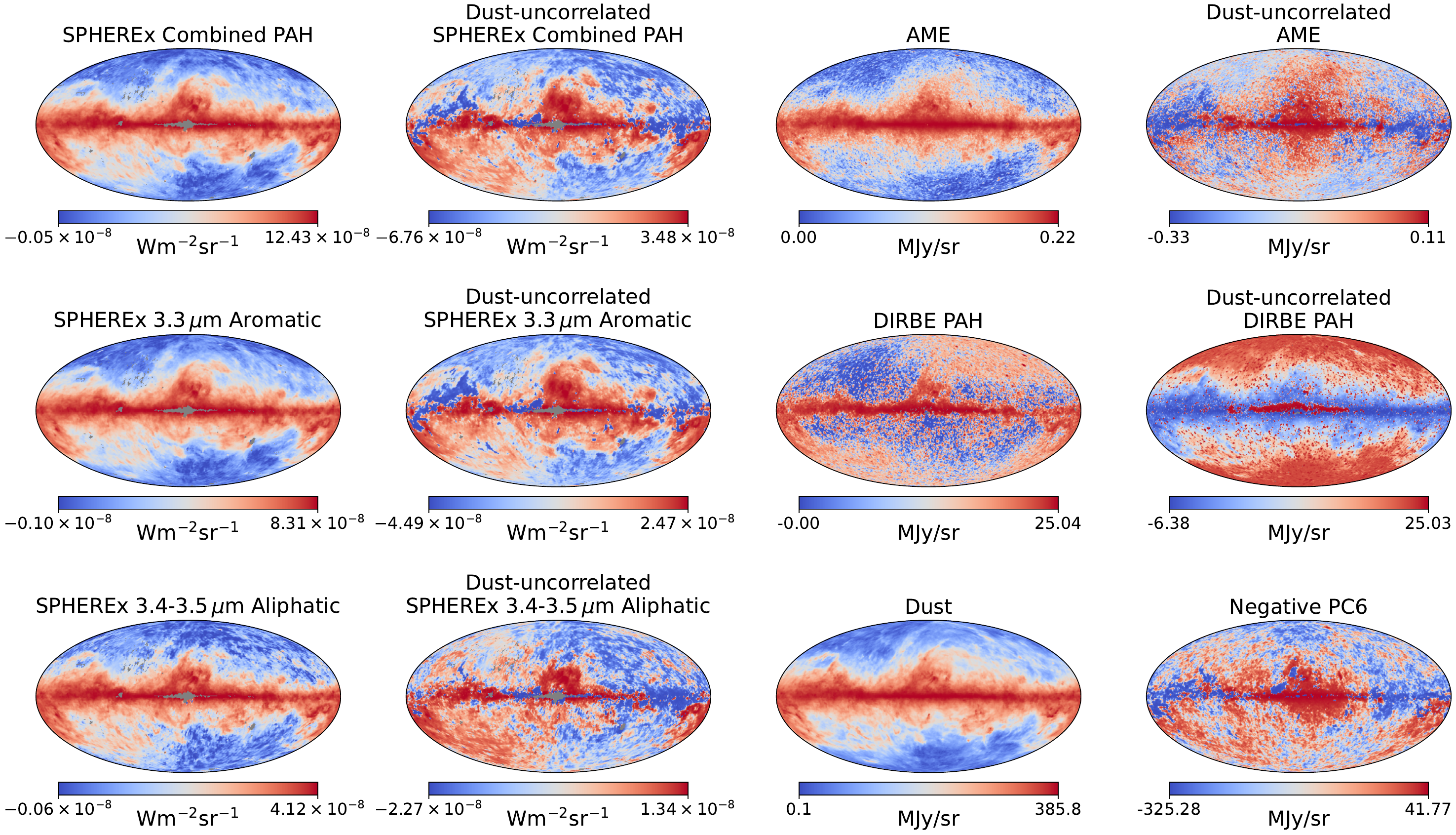}

\caption{
Spatial templates of the physical emission tracers alongside their dust-uncorrelated counterparts. \textit{First and second columns:} SPHEREx-derived PAH tracers (combined, aromatic, and aliphatic transitions) and their corresponding dust-uncorrelated maps, respectively. \textit{Third and fourth columns:} AME tracer and its uncorrelated counterpart (first row), the DIRBE-derived PAH component and its uncorrelated counterpart (second row), and the thermal dust tracer alongside the the opposite map of PC6 component (third row). Masked pixels are displayed in gray. The color scale is normalized using histogram equalization to enhance the visual contrast. 
}
\label{fig:pah_ame_dust_pca6_tracers}
\end{figure*}

Furthermore, we find that the PC7 and PC8 eigenvectors significantly correlate with the two spinning dust components SEDs, and are also highly correlated with one another. It is worth noting that PC6 also exhibits a $\sim 10\%$ and $\sim 14\%$ correlation, in the \texttt{1MBBsv} and \texttt{4MBBu} cases respectively, with a spinning dust component, indicating that AME contributes to this component as well. 

Finally, for the \texttt{4MBBu} model, the H$\alpha$-correlated MBB must be included as an extinction component rather than a standard additive component to reduce the residuals between the predicted and recovered PCs.

\begin{figure*}[t]
\plotone{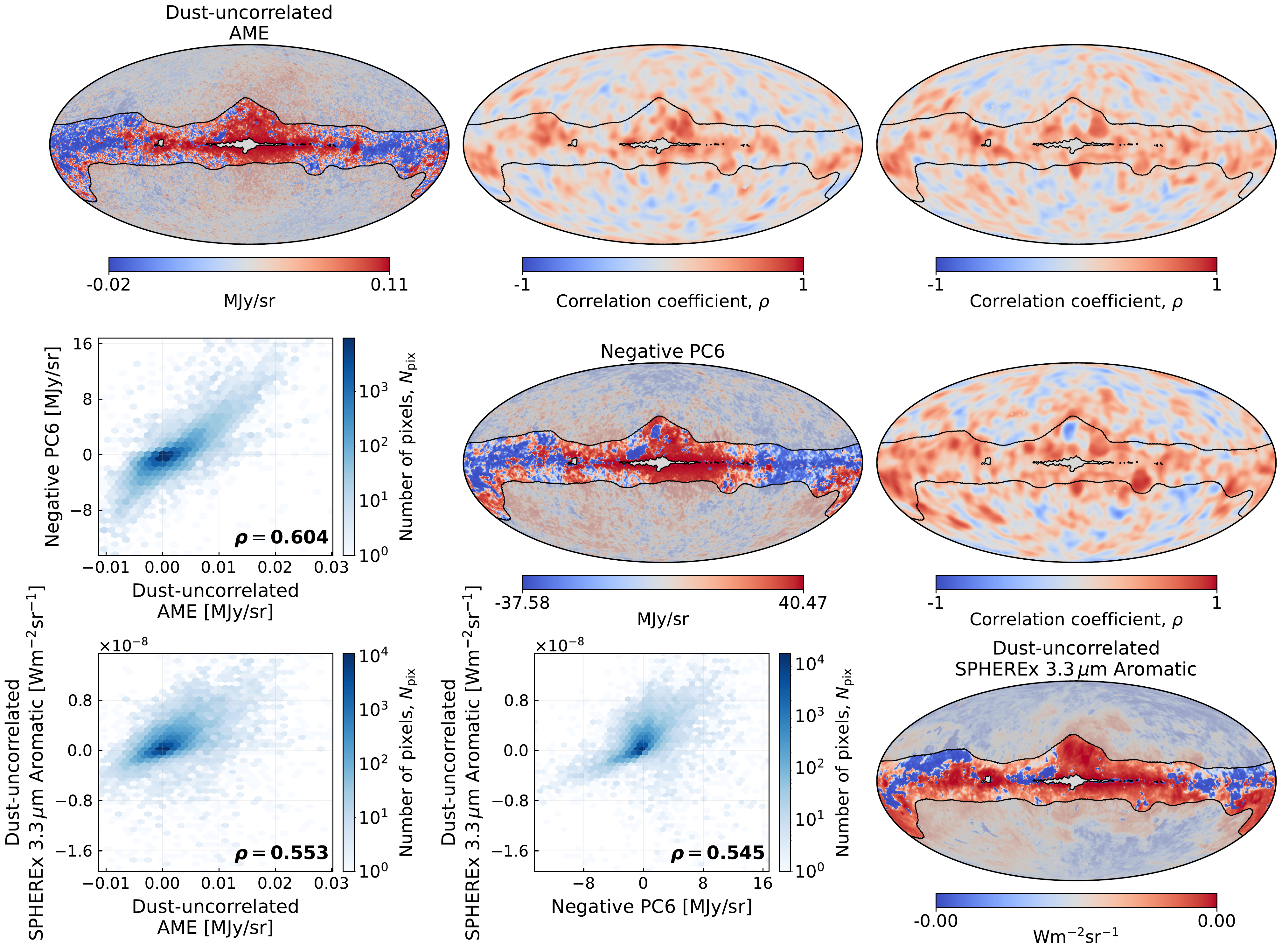}
\caption{\textit{Diagonal:} Dust-uncorrelated AME, negative PC6, and dust-uncorrelated SPHEREx $3.3\,\mu$m Aromatic emission. High Galactic latitudes are shaded, retaining an unmasked region of 30\% along the Galactic plane. \textit{Lower triangle:} T--T scatter plots, derived from the unmasked pixels in the Galactic plane. \textit{Upper triangle:} Local spatial correlation maps computed within circular disks of 6$^{\circ}$ radius. In all off-diagonal panels, the pair of components being compared corresponds to the intersecting row and column of the grid.}
\label{fig:local_r_uncorr}
\end{figure*}

Figure \ref{fig:norm_res_histograms_pca_comp} displays the normalized residual histograms between the recovered PC maps $\widetilde{M}$ and the predicted components $\widehat{M}$ derived from the parametric-to-PCA framework. The residual distributions show pronounced skewness and high kurtosis. These asymmetric, heavy tails are primarily driven by systematic over- and under-estimation of the foreground emission along the Galactic plane. In these regions, the increased physical complexity of the interstellar medium makes it challenging for the models to perfectly capture the spectral variations. When we evaluate these residuals using a more conservative 40\% Galactic plane mask, the distributions become significantly less skewed and the kurtosis drops. However, the residuals still remain non-Gaussian. We attribute this underlying non-Gaussianity to the fact that the PCA method imposes a single, global set of eigenvectors across the entire sky. Because actual foreground spectral properties vary spatially, relying on global templates cannot perfectly capture local spectral variations, even when allowing for higher-order components.

We observe that the \texttt{4MBBu} model explains better PC2 (which is thermal dust dominated). However, it underperforms compared to the \texttt{1MBBsv} model for the PC5 and PC6. This is because the third dust-like degree of freedom required for the PC6 needs higher spectral variability than a spatially uniform MBB can provide. This highlights that thermal dust models may require greater spectral complexity on small scales than the \texttt{4MBBu} model assumes. This finding is particularly relevant for $B$-mode CMB component separation, where the assumed spatial variability of spectral parameters creates a trade-off between foreground bias and signal-to-noise \citep{grumitt2020clustering,puglisi2022clustering,rizzieri2015clustering}.

Figure \ref{fig:corr_basis_comp_predicted_M} shows the correlation between the predicted ($\widehat{M}$) components and the true PCs ($\widetilde{M}$) for both the \texttt{4MBBu} and \texttt{1MBBsv} models. If the parametric physical model is a good approximation of the true sky emission, we expect a strong one-to-one correspondence between these two sets, resulting in correlation values approaching unity for the successfully modeled components. The results show that the \texttt{1MBBsv} physical model is robust enough to successfully explain up to the sixth component, which is the mode exhibiting AME signatures. Therefore, in the following section, we explore the cross-correlation between this specific component and various emissions like AME, dust, or PAH, as well as the rest of PCs with other tracers.

\subsection{Correlation with Tracers} \label{sec:xcorr_tracers}

In this section, we compare the recovered PCs to established tracers of various physical emission mechanisms. The results are split into two subsections: Section \ref{sec:xcorr_pah_ame_dust} where we explore the correlations between PC6, AME, thermal dust and PAH emissions, and Section \ref{sec:xcorr_other_tracers} where we explore the correlation between all PCs and other tracers.

\subsubsection{PAH, AME and Thermal Dust correlations} \label{sec:xcorr_pah_ame_dust}

We use the following tracer maps:

\begin{itemize}
	\item \textbf{PAH emission:} We use two different templates to trace PAH emission. First, following \citet{sponseller2025pah_ame} and \citet{pare2026pah_ame}, we derive a PAH template by performing a pixel-by-pixel least-squares fit to the four highest-frequency DIRBE bands. This procedure separates the observed emission into PAH, zodiacal light residuals, and starlight amplitudes, utilizing the Cosmoglobe DIRBE reprocessed data \citep{watts2024cosmoglobeDR2}. Second, we use an alternative PAH map derived from the newly reprocessed SPHEREx data \citep{cepeda-arroita2026spherex_pah}.
	
	\item \textbf{AME:} We use the \planck\ two-component spinning dust model evaluated at 30~GHz \citep{planck2016diffuse_components}.
	
	\item \textbf{Thermal dust:} We use the \planck's 545\,GHz map \citep{planck2020hfi_maps}.
	
\end{itemize}

By construction, the PCA components are mutually uncorrelated. Because thermal dust emission dominates the first PC, we construct a corresponding set of modified tracers (specifically for components such as PAH and AME) that are decorrelated from the thermal dust emission. To achieve this, we compute a scaling proportionality factor, $\alpha_{\bm{t}}$, between a given tracer map ($\bm{t}$) and the thermal dust map ($\bm{d}$) as follows:
\begin{equation}
	\alpha_{\bm{t}} = \dfrac{\mathrm{Cov}\left(\bm{t}, \bm{d}\right)}{\mathrm{Var}\left(\bm{d}\right)} \,,
\end{equation}
The dust-uncorrelated tracer map, $\bm{t}_{\rm unc}$, is then defined as:
\begin{equation}
	\bm{t}_{\rm unc} = \bm{t} - \alpha_{\bm{t}} \bm{d} \,.
\end{equation}

Notice that these dust-uncorrelated templates, are not physical, having even negative values in some regions along the Galactic plane. Rather, they are mathematically derived maps designed for direct comparison with the PCA PC maps, which can contain negative values. The listed tracers and their dust-uncorrelated counterparts, as well as the negative PC6 map, are shown in Figure \ref{fig:pah_ame_dust_pca6_tracers}.

We first compare the PAH templates, which exhibit distinct morphological differences between the DIRBE- and SPHEREx-derived tracers. The DIRBE PAH template is derived from the instrument's four highest-frequency bands, which contain significant bright stellar emission. Consequently, stellar contamination is highly present in the resulting map as compact sources. Furthermore, although the Cosmoglobe reprocessing of the DIRBE data \citep{watts2024cosmoglobeDR2,san2024cg2zodi} significantly reduced zodiacal light residuals, this contamination remains apparent in the DIRBE PAH template, in contrast to the SPHEREx-derived maps. Another limitation of the DIRBE tracer is that the fitting procedure only accounts for starlight via the DIRBE Faint Source Model (FSM) and lacks a continuous dust continuum component. This omission leads to an overestimation of PAH emission along the Galactic plane. Due to the high spectral-resolution, the SPHEREx-derived maps provide a much cleaner tracer, revealing that PAH emission is more ubiquitous and shows a stronger morphological similarity to both the thermal dust map and AME template. 

\citet{cepeda-arroita2026spherex_pah} provides three distinct PAH products: a combined radiance map, a 3.3\,$\mu$m aromatic component, and a 3.4–3.5\,$\mu$m aliphatic component. The combined map represents the total integrated emission of the 3\,$\mu$m complex. On the other hand, the 3.3\,$\mu$m aromatic map isolates the resilient carbon skeletons of the smallest PAHs, while the 3.4–3.5\,$\mu$m aliphatic map captures more fragile peripheral structures, such as methyl side groups, that are easily eroded by ultraviolet radiation. In the following, we use both the 3.3\,$\mu$m Aromatic and Combined PAH templates. Not only do they trace the smallest carbonaceous grains, but they are also more robustly calculated.

The AME, SPHEREx PAH, and thermal dust templates present strong mutual spatial correlations, with correlation coefficients ranging from approximately 0.95 to 0.97, depending on the adopted sky mask and correlation statistic. Such high correlations make it difficult to establish whether AME has a preference for PAH or thermal dust emission.

To study whether PAHs and AME emission are inherently correlated, we compare the dust-uncorrelated AME and SPHEREx $3.3\,\mu$m Aromatic templates with the negative PC6 map, searching for a residual association between AME and PAHs after removing their common correlation with thermal dust. Figure~\ref{fig:local_r_uncorr} presents these three maps along the diagonal, their pairwise local correlation maps in the upper triangular panels, and the corresponding T--T plots in the lower triangular panels. The T--T analysis is restricted to the Galactic plane region defined by the \planck\ Galactic mask, covering approximately 30\% of the sky and highlighted as the non-opaque region in the maps.

Visual inspection shows a high morphological resemblance among the three templates, including a suppression of emission towards the Galactic anticentre. This agreement is supported quantitatively by the correlation coefficients measured within the selected region: 0.60 between PC6 and the dust-uncorrelated AME template, 0.55 between the dust-uncorrelated SPHEREx $3.3\,\mu$m Aromatic and AME templates, and 0.55 between the dust-uncorrelated SPHEREx $3.3\,\mu$m Aromatic template and PC6\footnote{If the SPHEREx $3.3\,\mu$m Aromatic template is exchanged for the SPHEREx Combined PAH template, we obtain correlations of 0.53 and 0.50 with the dust-uncorrelated AME and PC6 templates, respectively.}.

\begin{figure}[t]
\plotone{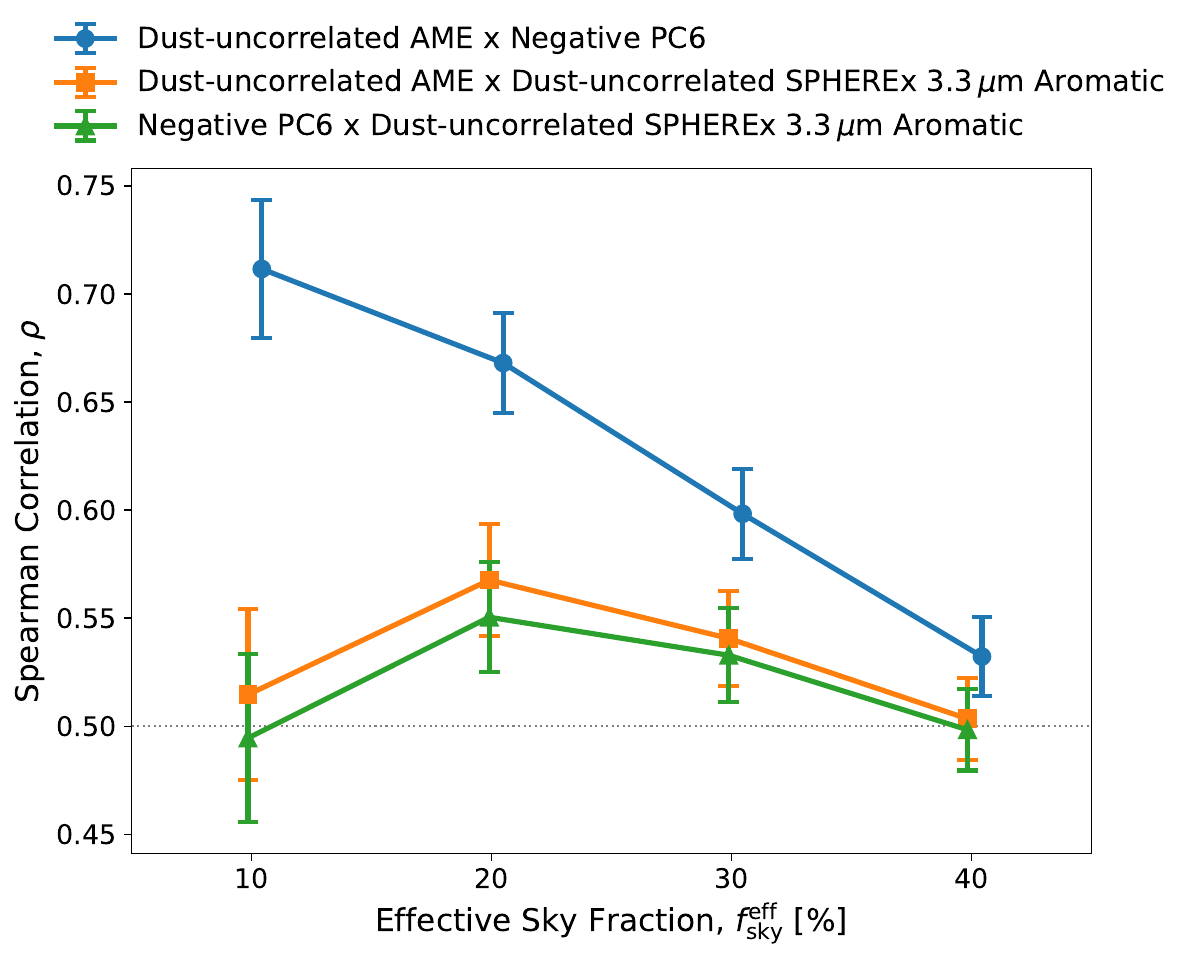}
\caption{Spearman correlation coefficients and $1\sigma$ uncertainties estimated using a spatial subsampling technique between the dust-uncorrelated AME and negative PC6 (blue circles), dust-uncorrelated AME and dust-uncorrelated SPHEREx $3.3\,\mu$m Aromatic (orange squares), and negative PC6 and dust-uncorrelated SPHEREx $3.3\,\mu$m Aromatic (green triangles), shown as a function of the effective sky fraction.}
\label{fig:fsky_correlation}
\end{figure}

We evaluate the robustness of these correlations in two ways:
\begin{itemize}
\item \textbf{Estimating the uncertainty of the correlation coefficient}: Because diffuse Galactic emission and beam smoothing introduce severe spatial autocorrelation across adjacent HEALPix pixels, standard pixel-by-pixel statistical errors artificially underestimate uncertainties. To derive robust bounds, we employ a Monte Carlo spatial subsampling technique. We compute the correlation across 1000 spatially independent grids, generated by randomly selecting valid pixels separated by a minimum of $3^\circ$ (three times the beam FWHM)\footnote{This yields approximately 350, 650, 950, and 1250 independent pixels drawn for effective sky fractions of 10\%, 20\%, 30\%, and 40\%, respectively.}.
\item \textbf{Studying the correlation across different sky fractions}: We investigate whether this correlation remains consistent for effective fractions between 10\% and 40\% of the Galactic plane using \planck\ Galactic masks. Because the higher latitudes are noisier, we focus only on regions closer to the Galactic plane.
\end{itemize}

Figure~\ref{fig:fsky_correlation} shows the Spearman correlation as a function of the pairwise effective sky fraction ($f_{\rm sky}^{\rm eff}$). We find that correlations involving the dust-uncorrelated SPHEREx $3.3\,\mu$m Aromatic template remain statistically consistent ($\rho \gtrsim 0.5$) across all evaluated sky fractions. These correlations peak at $f_{\rm sky} \sim 20\%$, reaching $\rho = 0.568 \pm 0.026$ for the dust-uncorrelated AME and $\rho = 0.550 \pm 0.025$ for the negative PC6. The correlation between the dust-uncorrelated AME and PC6 is strongest in the densest regions of the Galactic plane ($\rho \approx 0.71$ at $f_{\rm sky}^{\rm eff} \sim 10\%$) and gradually declines as more diffuse, higher-latitude sky is included (reaching $\rho \approx 0.53$ at $f_{\rm sky}^{\rm eff} \sim 40\%$). This overall stability confirms that the connection between AME, PC6, and PAHs persists throughout the diffuse ISM.

These correlations are encouraging, particularly considering that neither the \planck\ AME template nor PC6 provides an isolated measurement of AME. By construction, PC6 represents a linear combination of physical emission components and contains contributions from other foregrounds, see Section \ref{sec:xcorr_other_tracers}. Similarly, the \planck\ AME reconstruction is affected by degeneracies among low-frequency Galactic foregrounds, particularly synchrotron and free-free emission, resulting in the \planck\ Commander solution finding significantly more global AME at the expense of the synchrotron component compared to earlier \wmap\ analyses \citep{planck2016diffuse_components,planck2015lowfreqforegrounds}. An example of these limitations is the presence, in the dust-uncorrelated AME template, of a structure that resembles the Galactic microwave Haze which we discuss in Section \ref{sec:haze}.

\begin{figure*}[t]
\plotone{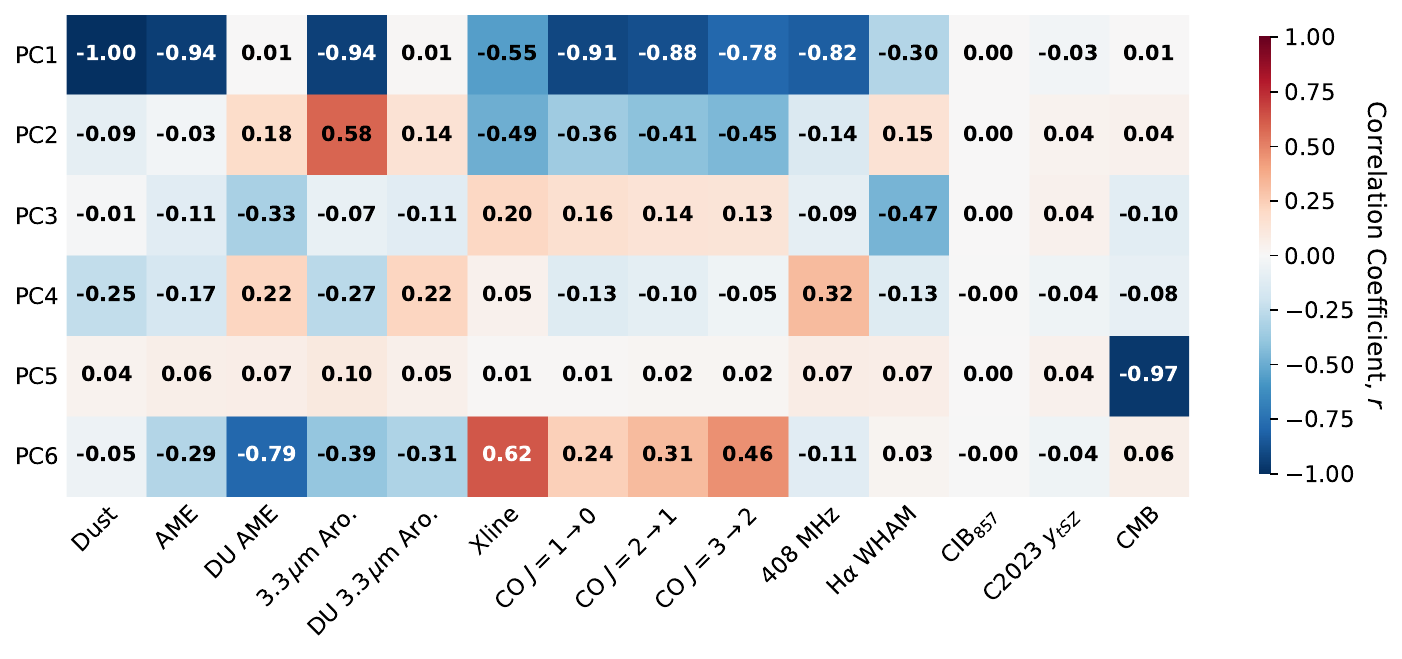}
\caption{Full-sky Pearson correlation coefficient between the PCs ($y$-axis) and the tracers described ($x$-axis). DU stands for dust-uncorrelated.}
\label{fig:xcorr_pah_ame_dust_pca_comp}
\end{figure*}

\subsubsection{Correlations With Other Tracers} \label{sec:xcorr_other_tracers}
We also evaluate the statistical relationship between the PCs and other physical emission mechanisms by computing the overall Pearson correlation coefficient ($r$) between the first six full-sky PCs and the following tracer maps\footnote{ These auxiliary maps were obtained from publicly available archives, including the Legacy Archive for Microwave Background Data Analysis (\href{https://lambda.gsfc.nasa.gov/}{LAMBDA}), the \planck\ Legacy Archive (\href{https://pla.esac.esa.int/}{PLA}), the \href{https://portal.nersc.gov/project/cmb/Planck_Revisited/co/}{NERSC data portal} for the CO emission line maps, and \href{ https://doi.org/10.5281/zenodo.18876142}{Zenodo} for the $y$ map.}:
\begin{itemize}
    \item \textbf{Molecular lines:} We utilize CO emission line maps reprocessed by \citet{ghosh2024co}, alongside the X-line (unidentified molecular line emission) map provided by the \planck\ collaboration \citep{planck2016diffuse_components}.
    \item \textbf{Synchrotron:} We use the reprocessed version of the Haslam 408\,MHz map \citep{haslam1982survey,remazeilles2015haslam}.
    \item \textbf{Free-free:} We use the H$\alpha$ intensity map from the Wisconsin H-Alpha Mapper (WHAM) \citep{haffner2010wham}.
    \item \textbf{Cosmic Infrared Background (CIB):} We use the \planck\ CIB emission map at 857\,GHz derived using the GNILC algorithm \citep{planck2016cib}.
    \item \textbf{tSZ effect:} We use the improved  $y$-map solution from \citet{chandran2026ytsz} using \planck\ PR4 data.
    \item \textbf{Cosmic Microwave Background (CMB):} We use the SMICA CMB solution from \citet{planck2016cmb}.
\end{itemize}

The results are summarized in Figure~\ref{fig:xcorr_pah_ame_dust_pca_comp}.

It is important to note that the correlation coefficients are not expected to be close to unity (except for PC1). This is because the PCs are mathematically constructed to be mutually uncorrelated, whereas the physical tracer maps listed above have not been mutually decorrelated. We find the following high correlations between tracers and PCs:

\begin{itemize}
    \item \textbf{PC1:} This component contains most of the variance and, as expected, is dominated by thermal dust, showing a perfect anti-correlation with the thermal dust template ($r = -1.00$)\footnote{Consequently, by construction of the PCA, all subsequent components are mathematically uncorrelated with this diffuse thermal dust emission, which is reflected by the lower correlation values between the dust template and the remaining PCs.}. It also exhibits high correlations with other tracers. This occurs for two reasons: first, these other emissions also contribute to the variance captured by PC1; second, diffuse astrophysical emissions are generally correlated with one another. Reassuringly, PC1 shows near-zero correlation with the explicitly dust-uncorrelated templates (e.g., AME Unc.).  
    
    \item \textbf{PC2:} This component also contains significant dust-related information, correlating strongly with molecular lines and the SPHEREx $3.3\,\mu$m Aromatic tracer ($r = 0.58$). This suggests that PC2 captures dust in denser, more complex environments, such as molecular clouds, whose physical properties deviate from the bulk diffuse dust isolated by the first component. 
    
    \item \textbf{PC3:} This component exhibits weaker correlations with dust-related templates but demonstrates a strong correlation with free-free tracers such as H$\alpha$ ($r = -0.47$), consistent with expectations from Section \ref{sec:pca_results}. We also observe a modest correlation between PC3 and the SMICA CMB map, which accounts for the CMB pattern visible at high latitudes in PC3. However, the overall correlation with the CMB remains relatively low because the Galactic plane morphology in PC3 does not resemble the CMB.

    \item \textbf{PC4:} As expected, this component shows a notable correlation with synchrotron emission ($r = 0.32$ at 408\,MHz). It also exhibits moderate correlations with dust, AME, and PAH, which likely arise from the intrinsic astrophysical correlation between synchrotron emission and thermal dust and mixing of genuine components in the PCs.

    \item \textbf{PC5:} This component, previously identified with CMB emission, shows a nearly perfect anti-correlation with the SMICA map ($r = -0.97$) and expectedly negligible correlations with all other tracers.

    \item \textbf{PC6:} As shown in the previous section, PC6 has a high correlation with both the dust-uncorrelated AME template ($r = -0.79$) and the SPHEREx-derived PAH templates ($r = -0.39$ for the 3.3\,$\mu$m Aromatic template, and $r = -0.31$ for dust-uncorrelated 3.3\,$\mu$m Aromatic template). It should be noted that this component likely suffers from noise at high latitudes and leakage from other components. PC6 is also highly correlated with the tSZ effect ($r = -0.54$), which is compatible with previous results showing that the $T$ transformation matrix favored a dust-like or tSZ SED. Finally, we find a strong positive correlation ($r = 0.62$) between the X-line, which traces emission from denser molecular transitions \citep{planck2016diffuse_components}, and PC6. Since we subtracted the molecular lines from the data before the PCA analysis, this strong correlation suggests that the AME emission captured by PC6 may be linked to the physical conditions within dense molecular clouds. We explore this hypothesis in detail in Section  \ref{sec:dense_molecular_clouds}.
\end{itemize}

\section{Dense Molecular Clouds} \label{sec:dense_molecular_clouds}
Motivated by the strong correlation found between PC6 and the X-line, this section explores the relationship between AME, thermal dust, and PAHs within dense interstellar environments. To achieve this, we analyze the $13242$  sources from the \planck\ Galactic Cold Clumps (PGCC) Catalog \citep{planck2016pgcc}. The PGCC sources are characterized by low temperatures and high column densities, directly corresponding to dense molecular clouds and prestellar cores.

\begin{figure}[t]
\plotone{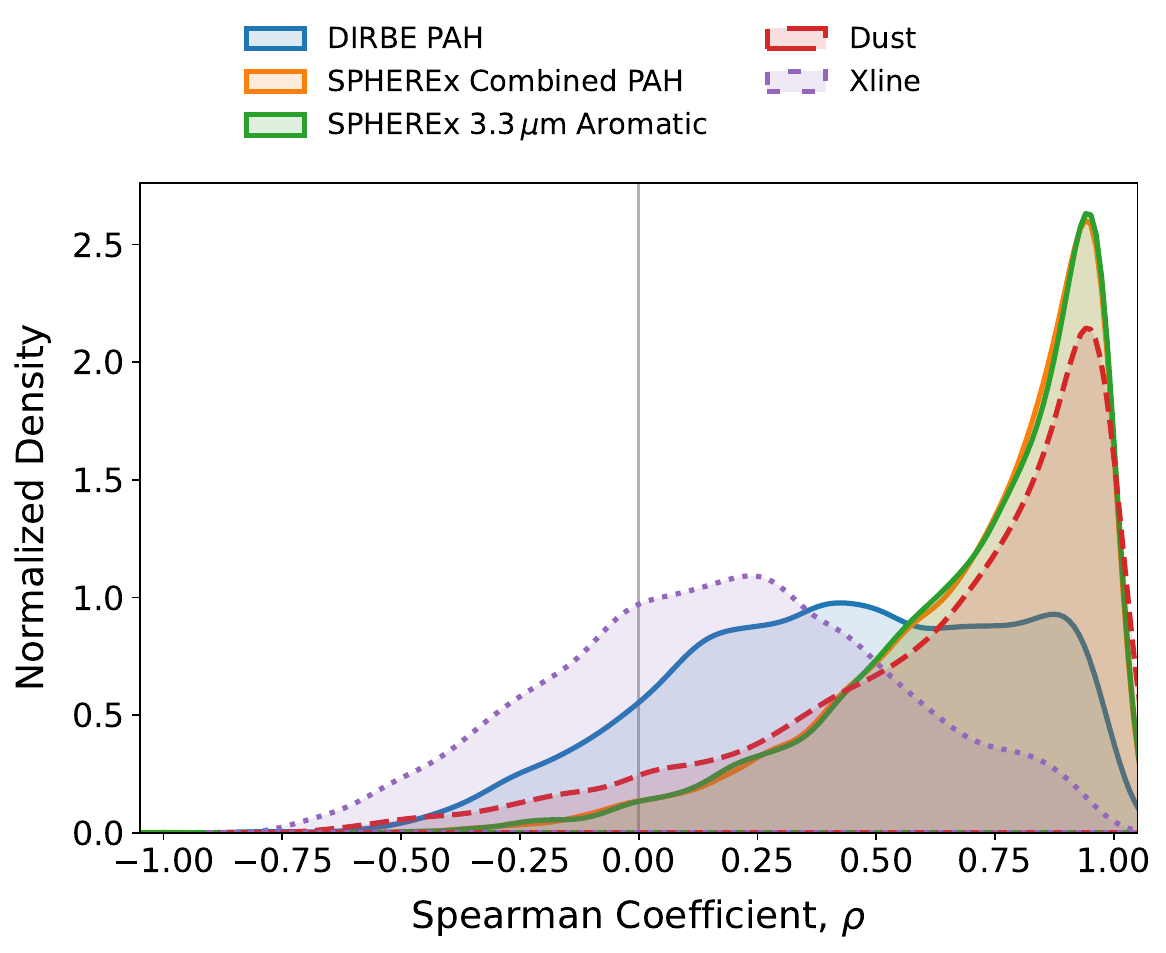}
\caption{Global distribution of the Spearman rank coefficient ($\rho$) between AME and different tracers across the PGCC  sources. The plot displays the Kernel Density Estimates. Each curve is independently normalized. }
\label{fig:pdf_spearman_coefficient}
\end{figure}

Following the methodology presented in \citet{sponseller2025pah_ame}, \added{we evaluate the spatial correlation between the AME template and various astrophysical tracers using the Spearman rank correlation coefficient ($\rho$). Prior to calculating the correlation, the raw thermal dust and SPHEREx PAH templates are smoothed to a full width at half maximum (FWHM) of $1^\circ$and downgraded to a HEALPix resolution of $N_{\rm side} = 256$ to match the native resolution of the AME and X-line templates. For each source in the catalog, we extract a $4^{\circ} \times 4^{\circ}$ square patch centered on the source coordinates. To account for the strong spatial autocorrelation induced by the $1^\circ$ beam and to preserve the true number of spatial degrees of freedom, these spherical patches are projected onto a 2D flat-sky grid using a $12 \times 12$ pixel array, effectively sampling the region at 3 pixels per beam FWHM. Using these semi-independent spatial elements, we apply an empirical bootstrap resampling technique with 500 iterations per region to estimate the statistical uncertainties on the correlations ($\rho_{\rm AME, dust}$ and $\rho_{\rm AME, PAH}$). The final correlation coefficient for a given patch is defined as the mean of its bootstrap distribution, with the $1\sigma$ uncertainty given by the standard deviation.} The resulting distributions of the correlation coefficients for the different tracers are shown in Figure \ref{fig:pdf_spearman_coefficient}.

\begin{figure}[t]
\centering
\includegraphics[width=\linewidth]{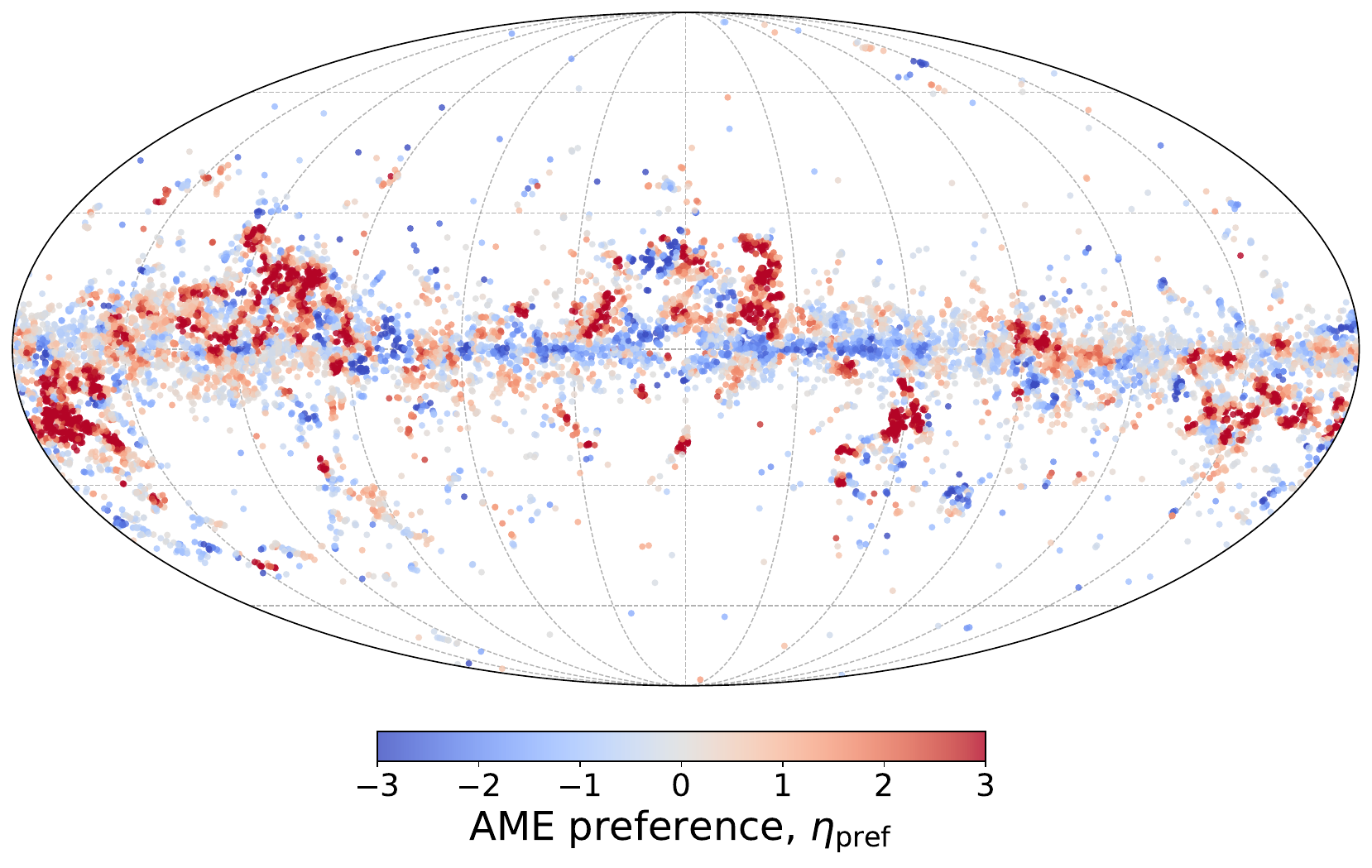}
\caption{PGCC sources AME preference ($\eta_{\rm pref}$) for the 3.3 $\mu$m Aromatic tracer. The sources showing preference for PAHs (thermal dust) are highlighted in red (blue).}
\label{fig:map_ame_preference}
\end{figure}

We find that AME generally correlates more strongly with both thermal dust and PAHs than with the X-line template in the neighborhood of these sources. To quantify whether AME  resembles more PAH emission or large thermal dust in a given environment, we define a preference metric, 
\begin{equation}
    \eta_{\rm pref} = \dfrac{\rho_{\rm AME, PAH} - \rho_{\rm AME
    , dust}}{\sqrt{\sigma_{\rho_{\rm AME,PAH}}^2 + \sigma_{\rho_{\rm AME,dust}}^2}} \, .
    \label{eq:pah_preference}
\end{equation}
The AME preference for each source is displayed in a Mollweide projection in Figure \ref{fig:map_ame_preference}.

When using the legacy DIRBE PAH template, we find that only 16.5\% of sources exhibit a positive AME preference ($\eta_{\rm pref} > 0$). This is consistent with the 17\% value recovered by \citet{sponseller2025pah_ame} using the \planck\ AME sources catalog. However, if we use the SPHEREx Combined PAH ($3.3 \mu$m Aromatic) template, we find that 60.3\% (58.5\%) of the sources now exhibit a PAH preference over thermal dust. If we limit the analysis to sources with high significance ($|\eta_{\rm pref}|>3$), 89.3\% (86.3\%) sources show a PAH preference respectively. This result shows that in these dense compact sources, AME is better correlated with PAH than thermal dust. 

We investigate how the preference for PAHs over thermal dust depends on the local physical properties of the clouds. We evaluate the statistical relationship between $\eta_{\rm pref}$ and several physical parameters derived from the PGCC catalog, including hydrogen column density ($N_{\rm H_2}$), dust clump temperature ($T_c$), clump density ($n_{H_2}$), and distance ($D$). We compute the overall Spearman rank correlation ($r_S$) between each physical parameter and $\eta_{\rm pref}$. 

Because the $\sim 13,000$ PGCC sources are clustered and nearby sources often share overlapping map pixels, treating them as independent statistical measurements would underestimate our uncertainties. To account for spatial covariance, we estimate the 95\% confidence intervals using a spatial block-bootstrap technique. First, we divide the sky into large regions using HEALPix ($N_{\rm side}=8$) pixels. Rather than resampling individual sources, we randomly resample these entire sky blocks (with replacement) to generate 500 datasets and calculate $r_s$\footnote{To make this computationally efficient, we calculate global (full-sky) ranks for our parameters once, and compute summary statistics for the ranks within each spatial block. For each bootstrap iteration, we simply randomly draw and sum these pre-computed block summaries.}. We determine our 95\% confidence intervals by finding the $2.5^{\rm th}$ and $97.5^{\rm th}$ percentiles of the 500 resulting correlation scores.

\begin{figure}[t]
\plotone{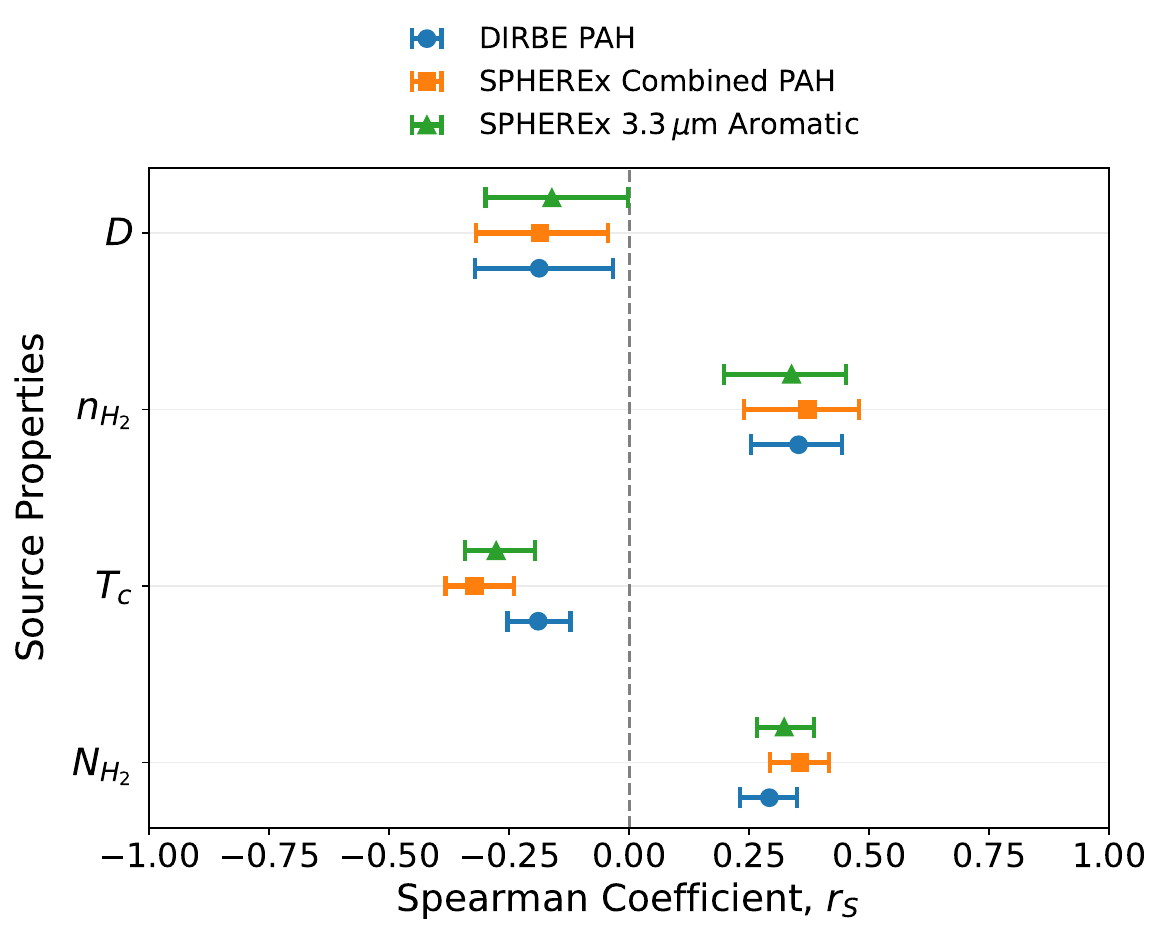}
\caption{Spearman correlation coefficients ($r_S$) between the AME preference ($\eta_{\rm pref}$) and various physical source properties: distance ($D$), volume density ($n_{H_2}$), column density ($N_{H_2}$), and clump temperature ($T_c$). Horizontal error bars indicate the asymmetric confidence intervals for each correlation.}
\label{fig:rho_preference_magnitudes}
\end{figure}

Figure~\ref{fig:rho_preference_magnitudes} presents the correlation values, with uncertainties estimated via the spatial block-bootstrap. We find that both column density and clump density exhibit a strong positive correlation with PAH preference, while the cold clump temperature shows an inverse correlation. We note that volume density and distance estimates are highly susceptible to beam dilution effects given the low angular resolution ($1^{\circ}$) of our tracer maps; therefore, we exclude them from our primary physical interpretation. Furthermore, column density ($N_{\rm H_2}$) is a derived quantity in the PGCC catalog, and is inversely proportional to $B_\nu(T_c)$. Consequently, $N_{\rm H_2}$ and $T_c$ are intrinsically coupled both mathematically and physically: the densest clumps are the most shielded from the interstellar radiation field, and thus they tend to be the coldest.

To determine whether the preference is driven by the cloud's density or its temperature, we perform a partial correlation analysis (detailed in Appendix \ref{sec:appendix_fixed_magnitudes}). By applying a within-block fixed-effects regression, we isolate the correlation between $N_{\rm H_2}$ and $\eta_{\rm pref}$ while removing the dependency for distance and clump temperature. 

\begin{figure}[t]
\plotone{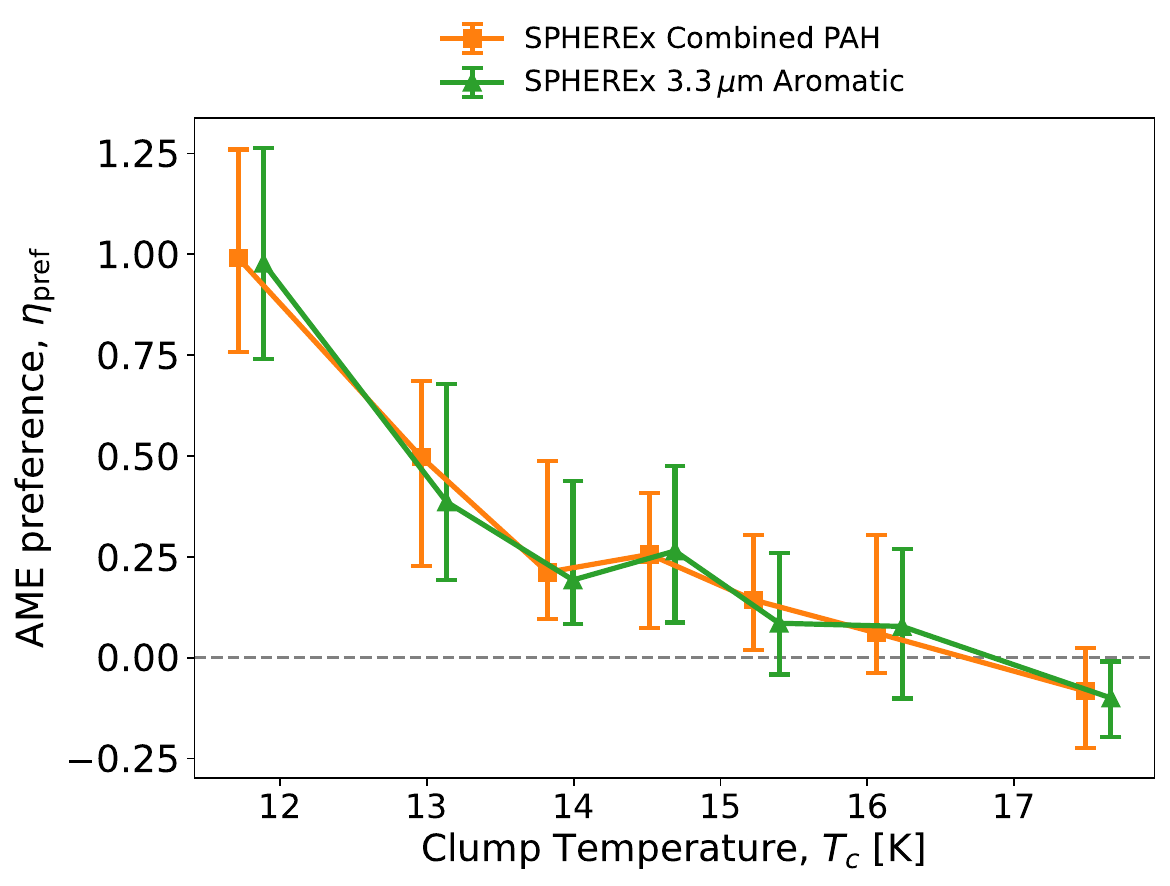}
\caption{Evolution of the AME preference ($\eta_{\rm pref}$) across different thermal environments for different PAH templates. The data are grouped into discrete $T_c$ bins, with markers showing the median $\eta_{\rm pref}$ and error bars representing the bootstrap confidence intervals for each bin. Markers for the different tracers are slightly offset horizontally to prevent overlapping.}
\label{fig:ame_preference_temparature}
\end{figure}

We find that when $D$ is introduced as a control variable, the partial correlation between $N_{\rm H_2}$ and $\eta_{\rm pref}$ reduces but it is still positive. When we also include $T_c$, the correlation drops to zero. We conclude that there is only a physical driver that has a fundamental relationship with the PAH preference and is related to the temperature of the ISM. This relationship is shown in Figure \ref{fig:ame_preference_temparature} where AME preference is binned by clump temperature ($T_c$). 

This inverse relationship between PAH preference and temperature can be explained by the freeze-out of dust grains in cold molecular clouds, which creates a ``core-envelope'' structure. \citet{ysard2011ame_denseclouds} propose two distinct scenarios for such environments. In the first scenario, small grains are physically depleted from the core, restricting both AME and PAH emission to the outer edge and creating matching ring-like morphologies. In the second scenario, if small grains survive in the dense core, gas collisions cause AME to peak centrally, while UV attenuation restricts PAH infrared emission to an outer ring, resulting in different spatial morphologies.

The first case occurs in the coldest environments ($T_c \lesssim 14$,K), where molecules freeze onto the surfaces of large dust grains to form ice mantles. When ultra-small grains, like PAHs and spinning dust carriers, collide with these icy grains, they stick and are removed from the free-floating population \citep{stepnik2003pah_depletion}. Because these small carriers are trapped in the cold core, they only survive as free-floating particles in the cloud's outer envelope, where exposure to interstellar radiation prevents freeze-out. Consequently, the colder the cloud core, the more heavily the small PAH and AME carriers are depleted from the center, restricting both emissions entirely to the outer shell.

Our results align with these two scenarios. In warmer clumps, where freeze-out is inefficient, free-floating small grains survive and spinning dust emission is not suppressed, unlike PAH emission that is affected by UV attenuation. AME then correlates with large-grain dust population, and the preference for PAH is weaker. In colder environments, when freeze-out is more likely, $\eta_{\rm pref}$ significantly increases, since both the spinning dust and PAH emission would be suppressed in the core, and be limited to the outter shell\footnote{We cannot directly test this hypothesis spatially with current data since the $1^\circ$ angular resolution of the \planck\ AME map can mix the dense core and the extended envelope emission, especially for distant sources.}. 

Because our catalog is restricted to dense, cold clumps, it does not capture the behavior of $\eta_{\rm pref}$ at higher temperatures. In warmer, less dense environments, UV radiation can penetrate more deeply to excite PAHs, while small dust grains remain free from freeze-out. Under these conditions, both components would actively emit throughout the region, and we would expect a reversal leading back to a higher PAH preference. This would imply that the PAH preference reaches a minimum at specific ISM conditions, i.e., when the environment is dense enough to attenuate the UV photons necessary for PAH excitation, yet warm enough that spinning dust carriers do not freeze out onto larger grains, allowing AME to emit in the clump cores.

While these results do not identify PAHs as the only carrier of spinning dust, since other very small grains with permanent electric dipoles could exhibit similar freeze-out behavior, they reinforce them as a strong candidate.

\section{Microwave Haze} \label{sec:haze}

\begin{figure*}[t!]  
    \plotone{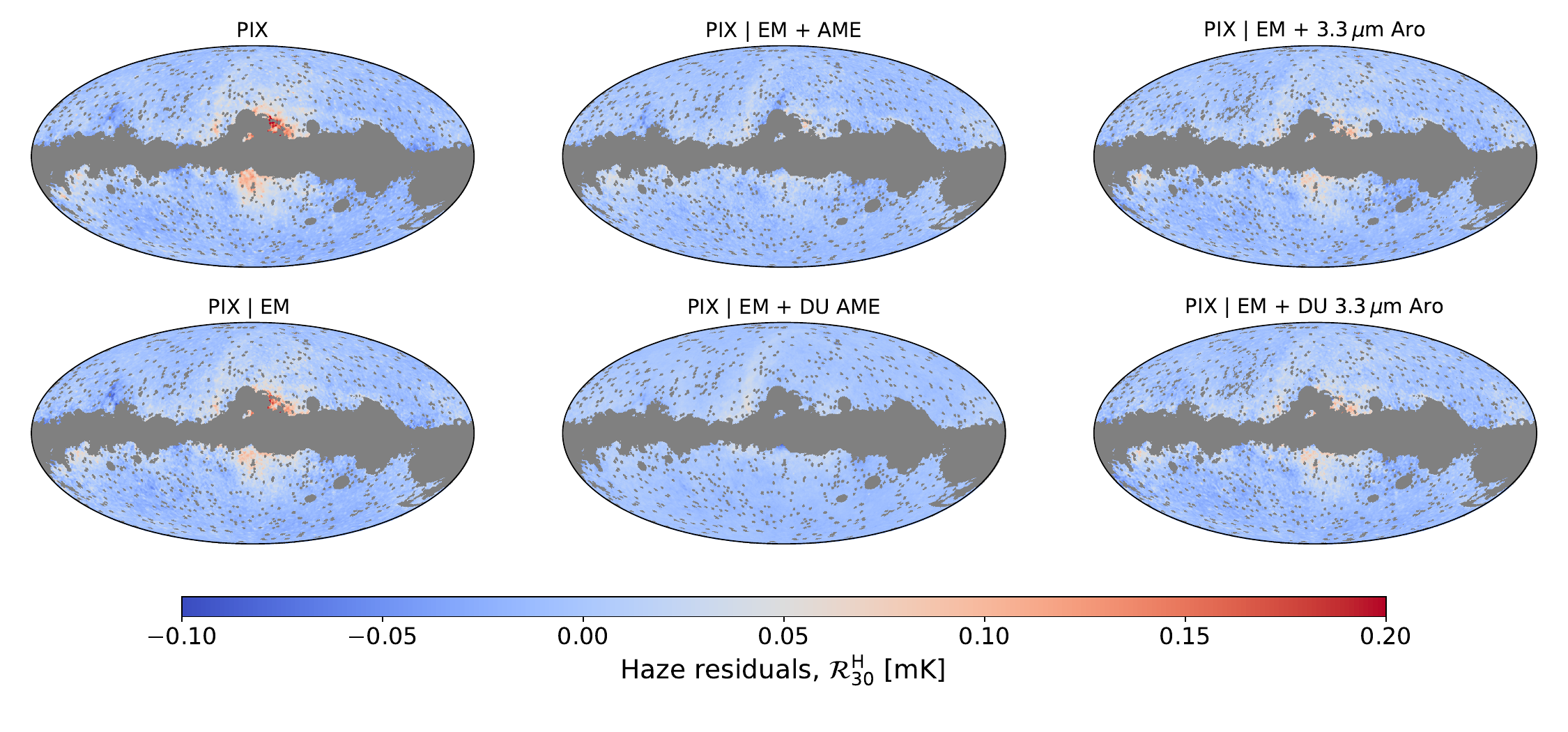}
    \caption{Haze residuals, defined as the sum of the fitted Haze template and the residuals from the template-fitting analysis. \textit{Left column:} Baseline models. The \textit{top} panel uses the standard template set from \citet{planck2013haze} (PIX), while the \textit{bottom} panel replaces the H$\alpha$ template with the dust-extinction-corrected emission measure (EM) map from \citet{planck2016diffuse_components} (PIX $\mid$ EM), baseline. \textit{Middle column:} Results obtained by adding the Commander AME tracer to the baseline fit. The \textit{top} panel includes the standard AME tracer, and the \textit{bottom} panel uses the dust-uncorrelated AME tracer. \textit{Right column:} Results obtained by adding SPHEREx PAH templates to the baseline fit. The \textit{top} panel includes the $3.3\,\mu$m Aromatic template, and the \textit{bottom} panel uses its dust-uncorrelated version.}
    \label{fig:haze_residuals}
\end{figure*}

The Haze is a diffuse microwave excess extending above and below the Galactic centre. It was first identified in \wmap\ observations by \citet{finkbeiner2004haze}, who initially attributed it to free-free emission. Subsequently, \citet{dobler2008haze} characterized the Haze as hard-spectrum synchrotron radiation arising from an unknown population of relativistic electrons. Its spectrum was later measured with greater precision using combined \planck\ and \wmap\ data \citep{planck2013haze}, yielding a spectral index of $\beta_{\rm haze}=-2.56\pm0.05$. More recently, the addition of QUIJOTE MFI observations \citep{rubinomartin2023mfi,guidi2023quijote_haze} provided an updated index of $\beta_{\rm haze}=-2.79\pm0.08$. Both measurements indicate a spectrum that is notably flatter than that of the diffuse Galactic synchrotron emission, which aligns with the interpretation in terms of a hard-spectrum synchrotron.

The microwave haze is also morphologically associated with the Fermi bubbles, two large gamma-ray-emitting structures extending approximately $50^\circ$ above and below the Galactic centre \citep{su2010gammaray_bubbles,planck2013haze}. Related large-scale structures have been observed in soft X-rays by eROSITA \citep{predehl2020xray_bubbles} and in polarized radio emission by S-PASS \citep{carreti2013polarizedbubbles}, providing complementary evidence for energetic, magnetized outflows from the inner Galaxy. Although the origin and acceleration history of the relativistic particles remain uncertain, these multiwavelength observations suggest a connection with past activity in the Galactic centre, potentially driven by nuclear star formation or the central supermassive black hole.

Historically, the microwave haze was identified as an excess signal in \wmap\ and \planck\ frequency maps that could not be adequately described by conventional foreground templates. Early template-fitting analyses modeled these standard foregrounds using a 408\,MHz Haslam synchrotron template, a dust-corrected H$\alpha$ free-free template, and a far-infrared dust template (which accounted for both thermal dust and anomalous microwave emission, AME). Additional spatial templates were then introduced to capture the haze and residual Galactic disk emission \citep{finkbeiner2004haze,dobler2008haze,planck2013haze}. Interestingly, this haze excess disappears in the later \citet{planck2016diffuse_components} component separation analysis, as it is absorbed into the spinning-dust component, see Figure \ref{fig:pah_ame_dust_pca6_tracers}.

To investigate the relationship between the dust-uncorrelated AME and the microwave haze, we first reproduce the template-fitting analysis of \citet{planck2013haze} (hereafter PIX). For this analysis, all maps and templates are smoothed to a common angular resolution of $1^{\circ}$ FWHM and $N_{\rm side} = 128$. We apply the original PIX mask, which excludes regions of high dust extinction ($>1$\,mag), bright point sources from the \wmap\ and \planck\ ERCSC (30-143\,GHz) catalogues, specific large-scale local structures like the Magellanic Clouds, and regions with high H$\alpha$ intensity ($>10$\,R), leaving a usable sky fraction of 68\%.   We then systematically modify this baseline model by substituting and adding the AME and PAH templates introduced in Section \ref{sec:xcorr_tracers}. When including the SPHEREx templates in the fit, we additionally mask regions with missing SPHEREx data, which reduces the usable sky fraction by only 0.4\%.

Mathematically, following the PIX formalism, the observed emission $\mathbf{d}_{\nu}$ (an $N_{\rm pix} \times 1$ vector) at frequency $\nu$ can be modeled as a linear combination of spatial templates. In our case, we apply this exclusively to the CMB-subtracted \planck\ $\nu = 30$\,GHz map\footnote{We use the SMICA map to subtract the CMB.}:
\begin{equation}
\mathbf{d}_{\nu} = P \mathbf{a}_{\nu} \, ,
\label{eq:template_fitting}
\end{equation}
where $P$ is an $N_{\rm pix} \times N_t$ matrix with each column representing a specific template map. For our baseline PIX model, the templates included in $P$ are the 408\,MHz Haslam synchrotron map, the dust-corrected H$\alpha$ map, the far-infrared dust template, the spatial PIX haze template, and the residual Galactic disk template. The variable $\mathbf{a}_{\nu}$ is an $N_t \times 1$ vector of the corresponding scaling amplitudes. The least-squares solution for these amplitudes is given by:
\begin{equation}
\mathbf{a}_{\nu} = \left(P^T N_{\nu}^{-1} P\right)^{-1}\left(P^T N_{\nu}^{-1} \mathbf{d}_{\nu}\right) \, ,
\label{eq:scaling_template_fitting}
\end{equation}
where $N_{\nu}$ is the noise covariance matrix. Following PIX, we assume a uniform mean noise variance across all unmasked pixels for a given band. 

To ensure numerical stability when solving equation \ref{eq:scaling_template_fitting}, across datasets with very different dynamic ranges, all target data, uncertainties, and physical templates are converted to MJy/sr prior to the fit.  

Once the amplitudes are fitted, the isolated haze residual emission, $\mathcal{R}^{\rm H}_{\nu}$, is reconstructed by subtracting all non-haze components from the data:
\begin{equation}
\mathcal{R}^{\rm H}_{\nu} = \mathbf{d}_{\nu} - P \mathbf{a}_{\nu} + a_{\nu}^{\rm H} \mathbf{h} \, ,
\label{eq:haze_residual}
\end{equation}
where $\textbf{h}$ is the spatial haze template defined in PIX, and $a_{\nu}^{\rm H}$ is its corresponding best-fit amplitude at 30\,GHz. For comparison with previous literature, the isolated residual maps are converted back to thermodynamic temperature ($\mu$K$_{\rm CMB}$) at 30 GHz.

The results of this template-fitting procedure are presented in Figure \ref{fig:haze_residuals}. The top-left panel displays the recovered haze residual, $\mathcal{R}^{\rm H}_{30}$, using the original PIX template suite. The subsequent panels illustrate how this residual morphologically changes as we modify the foreground model or introduce new templates.

First, \citet{planck2015lowfreqforegrounds} noted that their scaled emission measure (EM) template for free-free emission exhibits an excess near the microwave haze feature when compared to the dust-corrected H$\alpha$ template. To test how this impacts the fit, we repeat the template-fitting analysis by substituting the H$\alpha$ template with the EM template from the Commander analysis \citep{planck2016diffuse_components}. The results are shown in the bottom-left panel. Although the residual emission around the haze is less bright, the microwave haze itself is still successfully recovered. In the following, we adopt the EM template to model the free-free emission.

In previous analyses, the spinning dust was assumed to have the same morphology as the thermal dust, and since they are dominant in different regimes, 10-60\,GHz versus frequencies higher than 100\,GHz respectively, the same template could be used. In this work, we explore the differences when we include a spinning dust template. First we show that if we include either the Commander AME template  or its dust-uncorrelated counterpart in the analysis, middle column of Figure \ref{fig:haze_residuals}, the microwave haze is no longer recovered as a distinct residual. This is expected as there were no residuals with a Haze like morphology in \citet{planck2016diffuse_components}. This result does not imply that AME is responsible for the microwave Haze. This is a result of not having enough sensitivity and frequency resolution to break degeneracies among low-frequency foregrounds, which leads to the spinning dust component absorbing the hard synchrotron emission. 

Conversely, if we assume the PAH template is a good tracer of AME, we can include the SPHEREx PAH or dust-uncorrelated SPHEREx PAH template to model the spinning dust. When doing so, a residual with a Haze-like structure still remains (see the right column of Figure \ref{fig:haze_residuals}). This aligns with the explanation that AME is not responsible for the Haze; rather, the Commander AME solution likely absorbs part of the hard-spectrum synchrotron emission associated with the Haze. 

\section{Conclusion} \label{sec:discussion}
A major observational challenge is that AME, large dust grains, and PAHs are largely co-located in the interstellar medium, leading to strong mutual correlations. To break these degeneracies, we apply PCA, a blind data-driven technique, to full-sky maps from Haslam, \wmap, and \planck. Since the thermal dust dominates in this frequency regime, the primary PCA component is composed mainly of thermal dust. Due to the PCA components mutual orthogonality, this mathematical framework splits the sky maps into dust-correlated and dust-uncorrelated PCs. Using a parametric-to-PCA projection framework, we identify a dust-uncorrelated Principal Component 6 (PC6) that contains significant AME. 

We calculate the spatial correlation between PC6, dust-uncorrelated PAH tracers, and a dust-uncorrelated \planck-derived AME tracer. These pairwise correlations are robust, exceeding $\rho \geq 0.5$, and remain consistent across Galactic cuts ranging from 10\% to 40\%. This result is particularly compelling given that both PC6 and the \planck\ AME template contain contaminating contributions from other emission mechanisms: the former due to mathematical mixing inherent to PCA, and the latter containing residuals from other low-frequency foregrounds, e.g., hard synchrotron emission (the microwave Haze). Ultimately, we demonstrate that the observed correlation between AME and PAHs is independent of their individual large correlation with large dust grains. This strongly favors PAHs as the physical carriers of diffuse AME.

Additionally, we compare the observed PCs to sets of predicted PCs derived via our parametric-to-PCA framework. To test the underlying physics of the dust emission, we evaluate two distinct thermal dust models: (1) a superposition of four MBBs with uniform spectral parameters along the line of sight, and (2) a single MBB incorporating spatial variations in its spectral parameters. The comparison between the predicted PCs from these frameworks and the observed PCs shows that the microwave data are significantly better explained by spatially varying dust properties rather than a superposition of multiple, spectrally uniform line-of-sight components.

We also investigate the spatial correlations among AME, PAHs, and thermal dust in dense molecular clouds, targeting the environments surrounding the 13,242 sources in the PGCC catalog. Our analysis reveals that AME correlates more strongly with SPHEREx PAH emission than with thermal dust in 60.3\% (combined tracer) and 58.5\% (aromatic tracer) of the analyzed regions. These percentages rise to 89.3\% and 86.3\% respectively, if we consider only sources with high significance ($|\eta_{\rm pref}| > 3$). Furthermore, the correlation between AME and PAHs increases systematically in colder clumps. This trend naturally aligns with the expected freeze-out of small dust grains in dense, cold cores, a process that restricts both AME and PAH emission primarily to the surrounding cloud envelopes.

Furthermore, we address the contamination of legacy AME templates by the microwave Haze. In previous component separation analyses (e.g., \planck\ Commander), the Haze feature was absorbed into the spinning dust component due to limited frequency resolution and degeneracies among low-frequency foregrounds. Through our template-fitting analysis, we demonstrate that substituting the \planck\ AME template with the SPHEREx PAH maps leaves the Haze structure clearly distinct as a residual. Assuming PAHs are a reliable tracer of spinning dust, this morphological separation implies that spinning dust does not source the Haze. Rather, it supports the interpretation of the Haze as hard-spectrum synchrotron emission, and confirms that existing microwave-derived AME templates suffer from substantial contamination by this unmodeled foreground.

Together, the persistence of AME–PAH correlations after thermal dust decorrelation, combined with the preference for SPHEREx PAH emission in cold-clump environments, establishes PAHs as strong candidate carriers for AME. These results support the spinning-PAH interpretation, though contributions from other small dust grains remain a possibility. Future high-resolution microwave observations will be essential to further test this physical connection and explore its environmental dependence.

\begin{acknowledgments}

EdlH’s research is supported by an appointment to the NASA Postdoctoral Program at the NASA Goddard Space Flight Center, administered by Oak Ridge Associated Universities under contract with NASA 80HQTR21CA005. 

The work presented is supported by NASA under ADAP award 80NSSC24K0623.

We acknowledge the use of the Legacy Archive for Microwave Background Data Analysis (LAMBDA), part of the High Energy Astrophysics Science Archive Center (HEASARC), which is a service of the Astrophysics Science Division at the NASA Goddard Space Flight Center. 
This research is based on observations obtained with \planck\ (\url{http://www.esa.int/Planck}), an ESA science mission with instruments and contributions directly funded by ESA Member States, NASA, and Canada. 
Furthermore, this publication makes use of data products from the Spectro-Photometer for the History of the Universe, Epoch of Reionization and Ices Explorer (SPHEREx), a joint project of the Jet Propulsion Laboratory and the California Institute of Technology, funded by the National Aeronautics and Space Administration.
During the preparation of this manuscript, the authors used the NASA ChatGSFC AI platform for language editing and coding assistance. The authors rigorously reviewed all text and code, and take full responsibility for the final content of the publication.

\end{acknowledgments}

\software{
	astropy \citep{astropy2013, astropy2018, astropy2022}, 
    camb \citep{lewis2000camb},
	healpy \citep{gorski2005healpix, Zonca2019healpy},   
    matplotlib \citep{hunter2007matplotlib},
    numpy \citep{harris2020numpy}, 
    pandas \citep{reback2020pandas},
    PySM \citep{Panexp2025pysm,Zonca2021pysm,Thorne2017pysm},
    scipy \citep{virtanen020sciPy}.
}


\appendix

\section{Moment Expansion Basis Verification with Simulations} \label{sec:appendix_pca_me_example}

\begin{figure*}[t]
\includegraphics[width=\linewidth, trim={0cm 0cm 0cm 0cm}, clip]{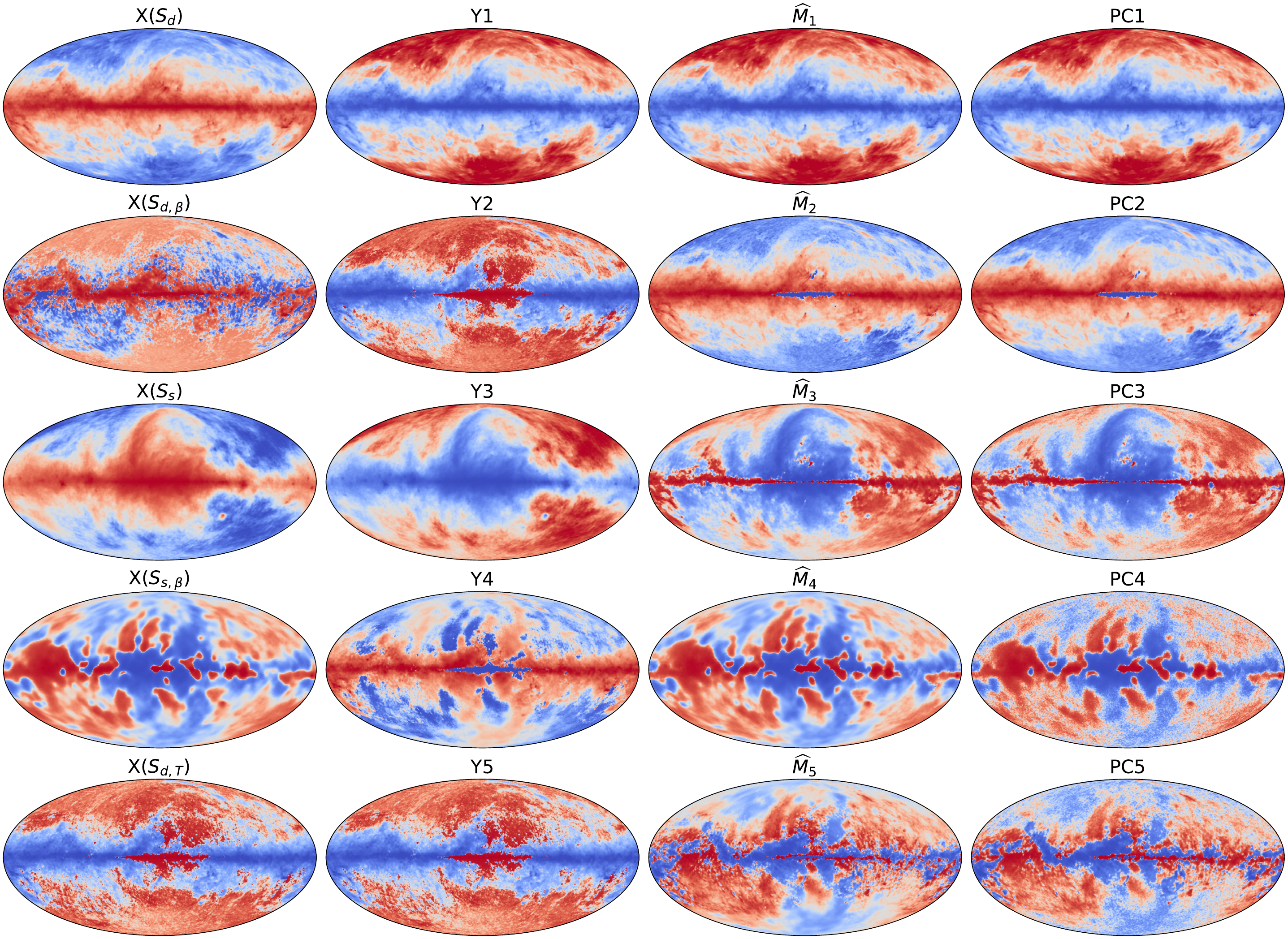}
\caption{\textit{First column:} physical amplitudes ($X$). \textit{Second column:} amplitudes after QR decomposition rotation ($Y$). \textit{Third column:} predicted PC components ($\widehat{M}$). \textit{Fourth column:} PC components obtained from PCA ($\widetilde{M}$).
\label{fig:me_expansion_amplitudes}}
\end{figure*}

In this section, we verify with simulations how well the predicted basis ($\widehat{S}$) and  components ($\widehat{M}$) derived from the parametric-to-PCA framework compare to the actual PCA eigenvectors ($\widetilde{S}$) and components ($\widetilde{M}$). We use noisy simulations of thermal dust and synchrotron emission. For the foregrounds we use the \textbf{d1s1} \texttt{PySM} models \citep{Panexp2025pysm} evaluated at the frequency channels of the following instruments: Haslam, \wmap, and \planck. The noise simulations are computed from the rms maps described in Section \ref{sec:data}. The simulations are generated at the original resolution of the instruments and then downgraded to a common $N_{\rm side}=128$, and $1^{\circ}$ FWHM.

The \textbf{d1} and \textbf{s1} models correspond to a MBB and a power law (PL) respectively. The MBB's SED and the first moments up to order 2 are the following:
\begin{align}
     & S_d = \left(\dfrac{\nu}{\nu_d}\right)^{\beta_d}\dfrac{B(\nu, T_d)}{B(\nu_d, T_d)} \, ,\\
     & S_{d,\beta^n}  =\dfrac{\partial^n}{\partial \beta_d^n}S_d = \left[\ln
\left({\dfrac{\nu}{\nu_d}}\right)\right]^nS_d \, ,\\
     & S_{d, T} = \dfrac{\partial}{\partial T_d}S_d = \dfrac{1}{T_d}\left(f(x) - f(x_0)\right)S_d \, ,\\
     & S_{d, T^2} = \dfrac{\partial}{\partial T_d}S_{d,T} = \dfrac{1}{T_d}\left(f(x) - f(x_0)\right)S_{d,T} - \dfrac{S_{d,T}}{T_d} - \dfrac{S_d}{T_d^2}\left(g(x)-g(x_0)\right) \, ,\\
     & S_{d,\beta T} = \dfrac{\partial}{\partial \beta_d}\dfrac{\partial}{\partial T_d}S_d = \dfrac{1}{T_d}\left(f(x) - f(x_0)\right)\log\left({\dfrac{\nu}{\nu_d}}\right)S_d \, ,
\end{align}
where:
\begin{equation}
    x = \dfrac{h\nu}{k_{B}T_d} \, , \quad
    x_0 = \dfrac{h\nu_d}{k_{B}T_d} \, , \quad
    f(x) = \dfrac{xe^{x}}{e^{x}-1} \, , \qquad
    g(x) = f(x)\left(1 - \dfrac{x}{e^x-1}\right)\,,
\end{equation}
while the PL's SED and its $n$-moments:
\begin{align}
     & S_s = \left(\dfrac{\nu}{\nu_s}\right)^{\beta_s} \, ,\\
     & S_{s,\beta^n}  =\dfrac{\partial^n}{\partial \beta_s^n}S_s = \left[\ln
\left({\dfrac{\nu}{\nu_s}}\right)\right]^nS_s \, .
\end{align}

\begin{figure*}[t!]
\centering
\includegraphics[width=\linewidth, trim={0cm 0cm 0cm 0cm}, clip]{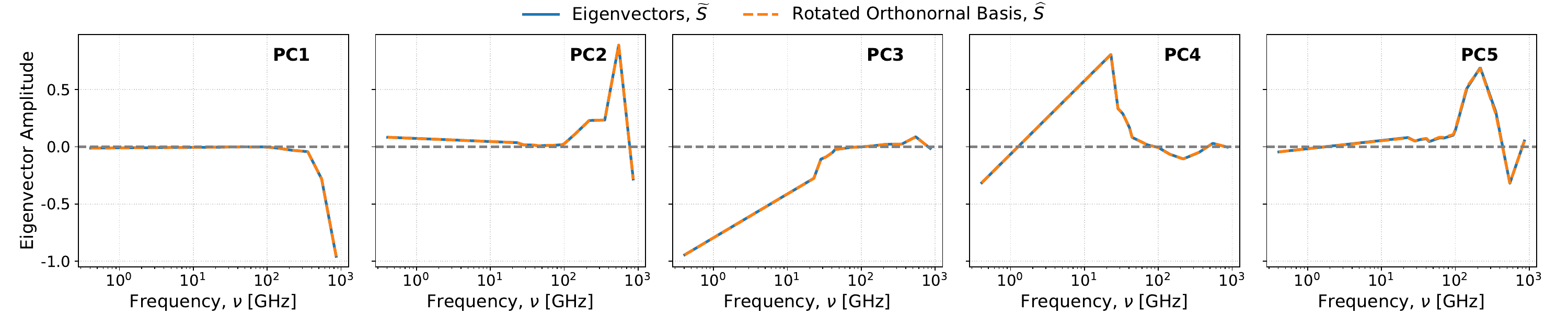}
\caption{Comparison of eigenvectors (solid blue) with the predicted eigenvectors from the parametric model (dashed orange). }
\label{fig:me_expansion_eigenvectors}
\end{figure*}

\begin{figure}[t]
\includegraphics[width=.5\linewidth]{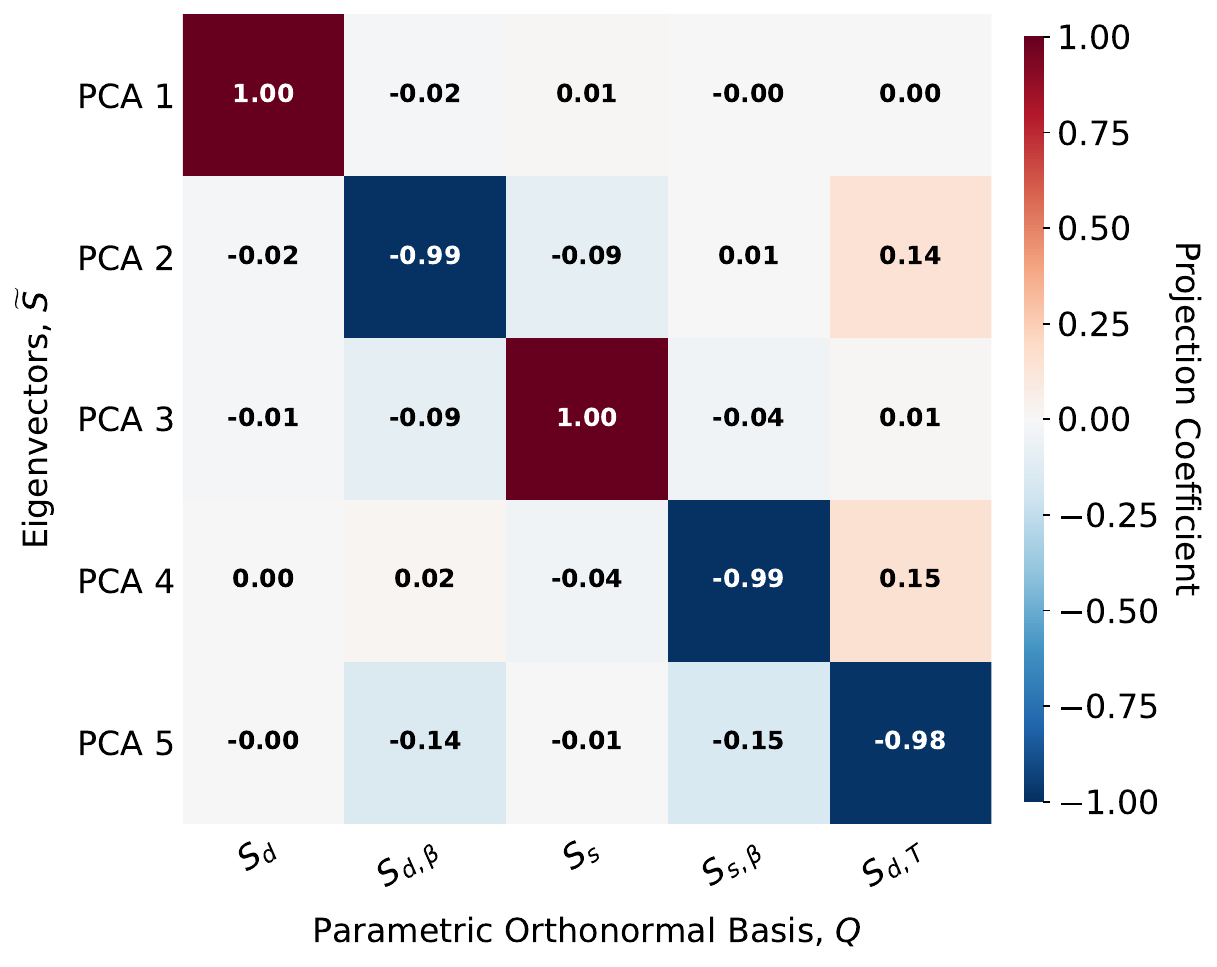}
\includegraphics[width=.5\linewidth]{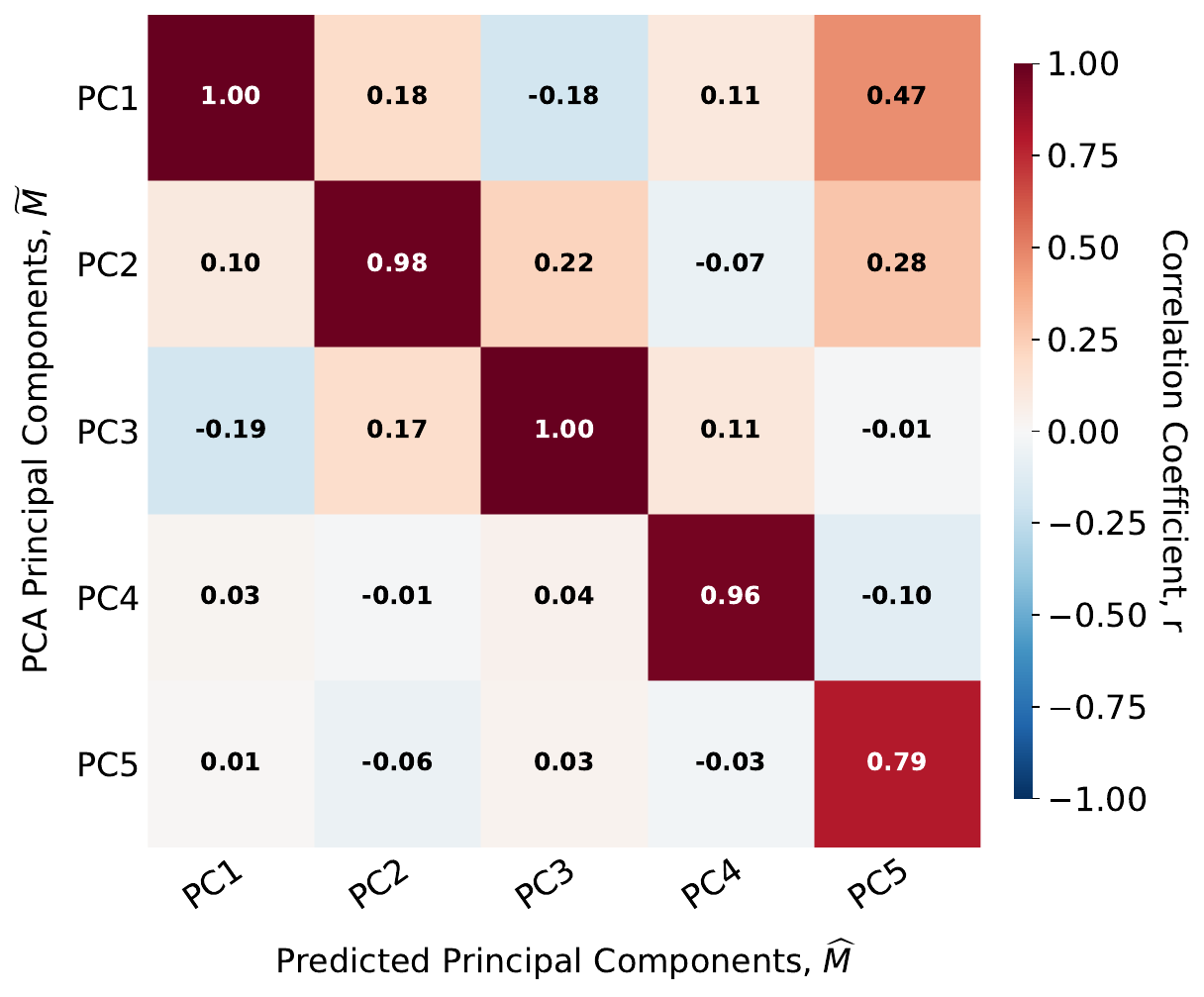}
\caption{\textit{Left:} transformation matrix $T$. It maps PCA eigenvectors into the orthonomal parametric $Q$ basis. \textit{Right:} Correlation matrix between the PCA PC maps ($\widetilde{M}$) and the predicted PC components ($\widehat{M}$).
\label{fig:me_expansion_matrices}}
\end{figure}

Figure \ref{fig:me_expansion_amplitudes} compares the amplitude maps for the components with enough signal-to-noise ratio: 
\begin{itemize}
    \item The first column shows the moment coefficient maps ($X$), in this case $A_d$, $A_d \Delta \beta_d$, $A_s$,  $A_s \Delta \beta_s$, and $A_d \Delta T_d$, using the derivative-vector convention of Equation~\ref{eq:moment_basis_amplitudes}.
    \item The second column shows the coefficient maps $Y=RX$ after the QR change of basis. 
    \item The third column depicts the predicted PC maps ($\widehat M$), obtained as $\widehat M^{\mathsf T}=T^{\mathsf T}Y$, where $T= Q^T\widetilde{S}^T$ and, $Q$ is obtained after applying QR decomposition to the weighted mixing matrix $\widetilde{A}$.
    \item Fourth column presents the true PCA components ($\widetilde{M}$).
\end{itemize} 
Figure~\ref{fig:me_expansion_eigenvectors} compares the PCA eigenvector  basis $\widetilde{S}$ with the predicted eigenvectors, $\widehat{S}= (QT)^{\mathsf T}=T^{\mathsf T}Q^{\mathsf T}$. Figure~\ref{fig:me_expansion_matrices} shows the overlap matrix $T$ and the spatial correlation matrix between the PCA and predicted PC maps. These diagnose different properties: $T$ measures spectral-subspace overlap, while the map correlations test spatial agreement. All these results showcase a great agreement between the predicted and obtained eigenvectors and PCs.

\section{Zero levels} \label{sec:appendix_zero_levels}

\begin{figure}[t]
\centering
\includegraphics[width=\linewidth, trim={0cm 0cm 0cm 0cm}, clip]{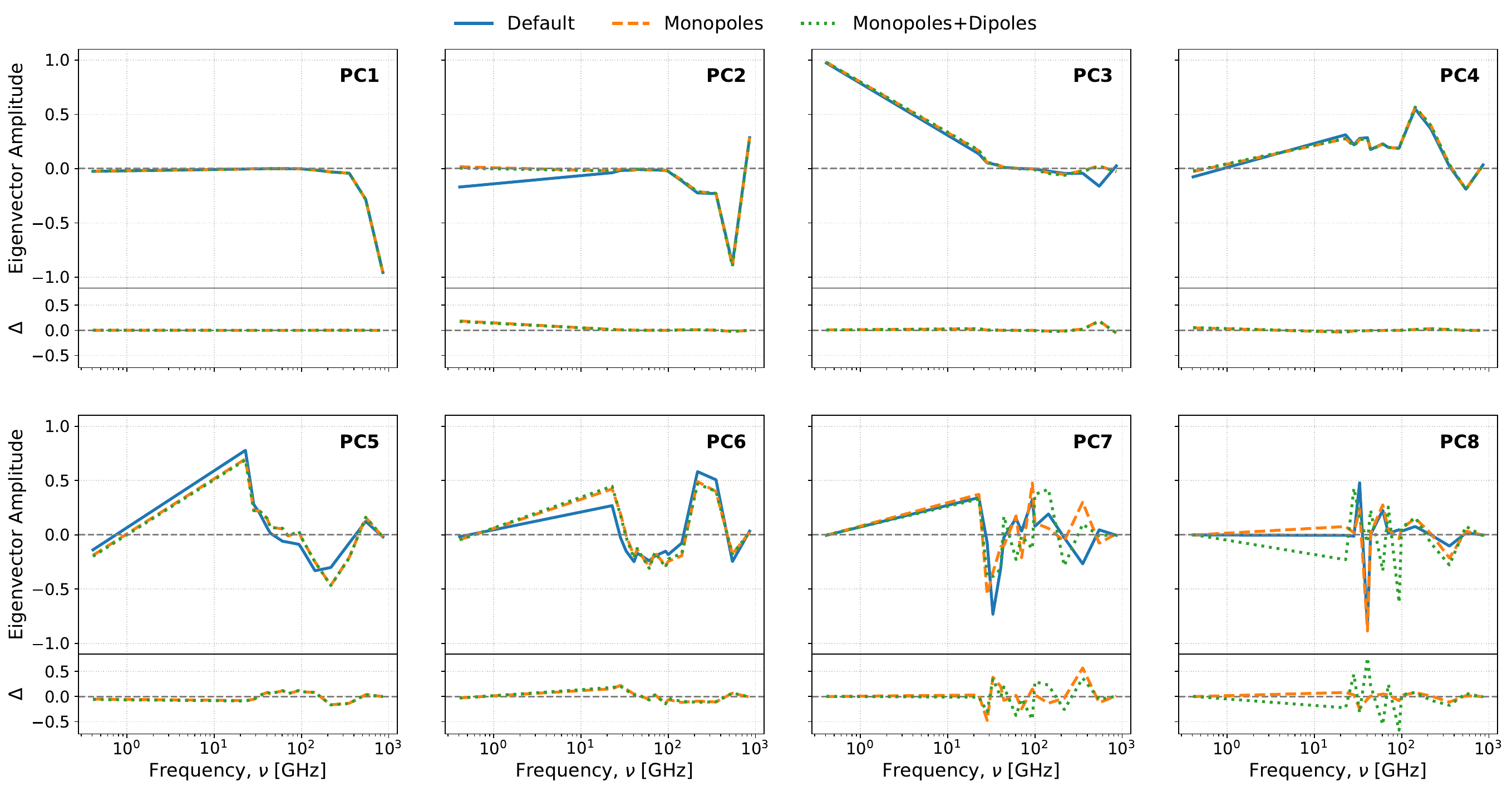}
\caption{Comparison of the eigenvectors $\widetilde{S}$ recovered from the same set of simulations under three zero-level error injection scenarios: \textit{Default} (solid blue), \textit{Monopoles} (dashed orange), and \textit{Monopoles+Dipoles} (dotted green).}
\label{fig:zero_levels_eigenvectors}
\end{figure}

Because \wmap\, and \planck\ were differential instruments, they could not perform absolute calibrations. This limitation renders their data susceptible to zero-level errors, meaning each frequency channel can have a different constant offset. These offset variations propagate into the recovered SEDs or, in our framework, the eigenvectors. Figure \ref{fig:zero_levels_eigenvectors} illustrates the impact of these offsets by comparing the eigenvectors $\widetilde{S}$ for different sets of microwave sky simulations. All the simulations contain CMB, \textbf{d1s1} foregrounds, and noise, at a resolution of $N_{\rm side}=64$ and smoothed to an FWHM of $2^{\circ}$. Then we consider three scenarios: no injected zero-level errors (\textit{Default}), injected monopoles (\textit{Monopoles}), and injected monopoles and dipoles (\textit{Monopoles+Dipoles}). The values of the monopoles and dipoles used in the analysis are the values reported in \citet{ingunn2017zero_levels}.

\begin{figure}[t]
\centering
\includegraphics[width=\linewidth, trim={0cm 0cm 0cm 0cm}, clip]{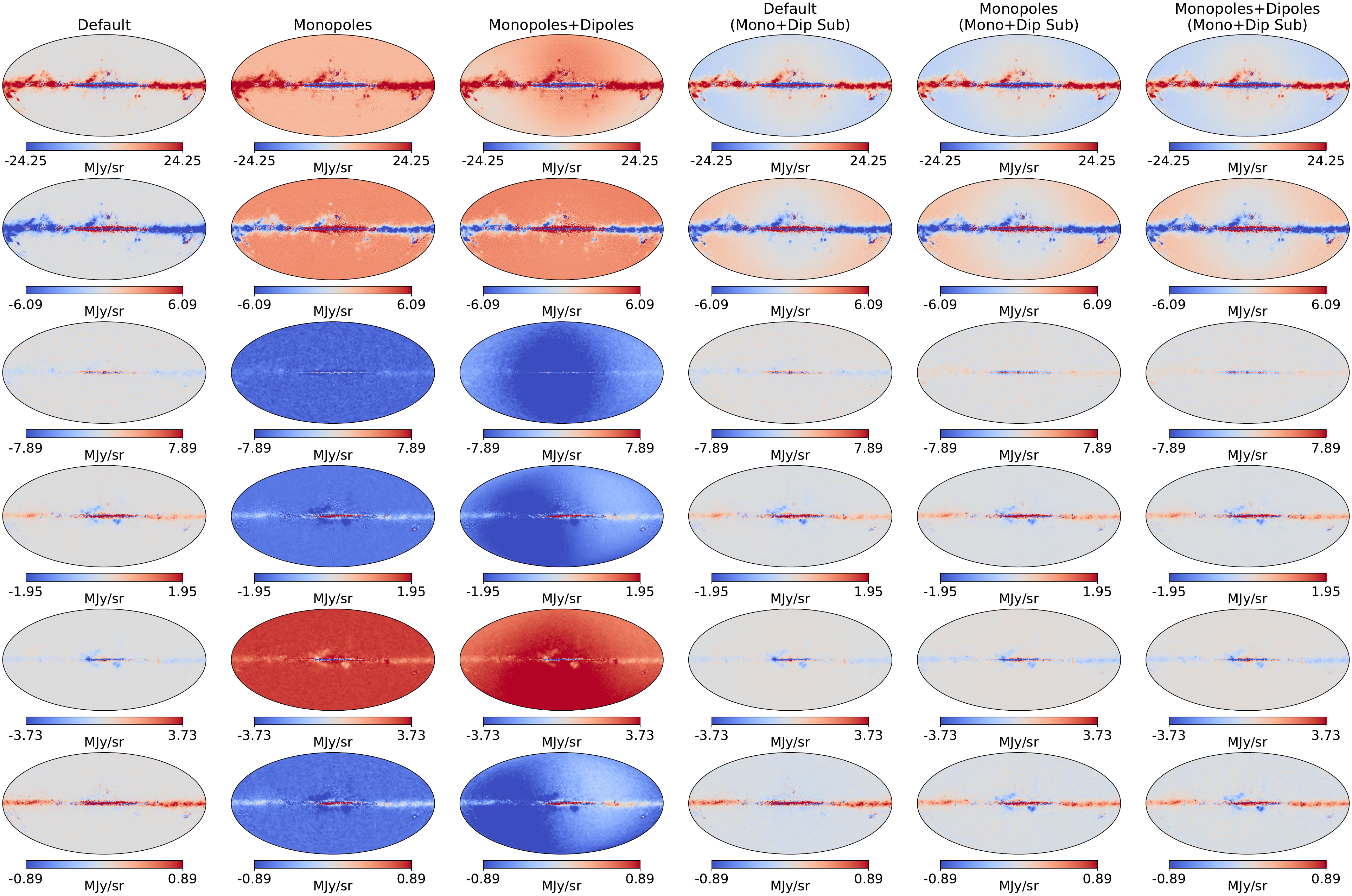}
\caption{Difference maps between the recovered PCA PCs $\widetilde{M}$ and the predicted components $\widehat{M}$. \textit{Columns 1--3:} Differences for the \textit{Default}, \textit{Monopoles}, and \textit{Monopoles+Dipoles} cases, respectively. \textit{Columns 4--6:} The same differences computed after subtracting the monopole and dipole contributions from both the PCA and predicted PCs.}
\label{fig:zero_levels_diff_maps}
\end{figure}

Next, we evaluate the differences between the recovered principal components ($\widetilde{M}$) across the three scenarios and the predicted components ($\widehat{M}$) derived from our parametric-to-PCA framework (see Figure \ref{fig:zero_levels_diff_maps}). The first three columns show the raw difference maps. Unsurprisingly, the dominant residuals in the \textit{Monopoles} and \textit{Monopoles+Dipoles} cases correspond directly to the injected large-scale modes. However, these monopole and dipole residuals can be effectively removed \textit{a posteriori}. This is demonstrated in the last three columns, where filtering out the mean and dipole\footnote{We use the routine \texttt{remove\_dipole} from healpy, the Python's HEALPix wrapper.} from both $\widetilde{M}$ and $\widehat{M}$ prior to differencing yields nearly identical residual maps across all three cases. 

\begin{figure}[t]
\centering
\includegraphics[width=\linewidth, trim={0cm 0cm 0cm 0cm}, clip]{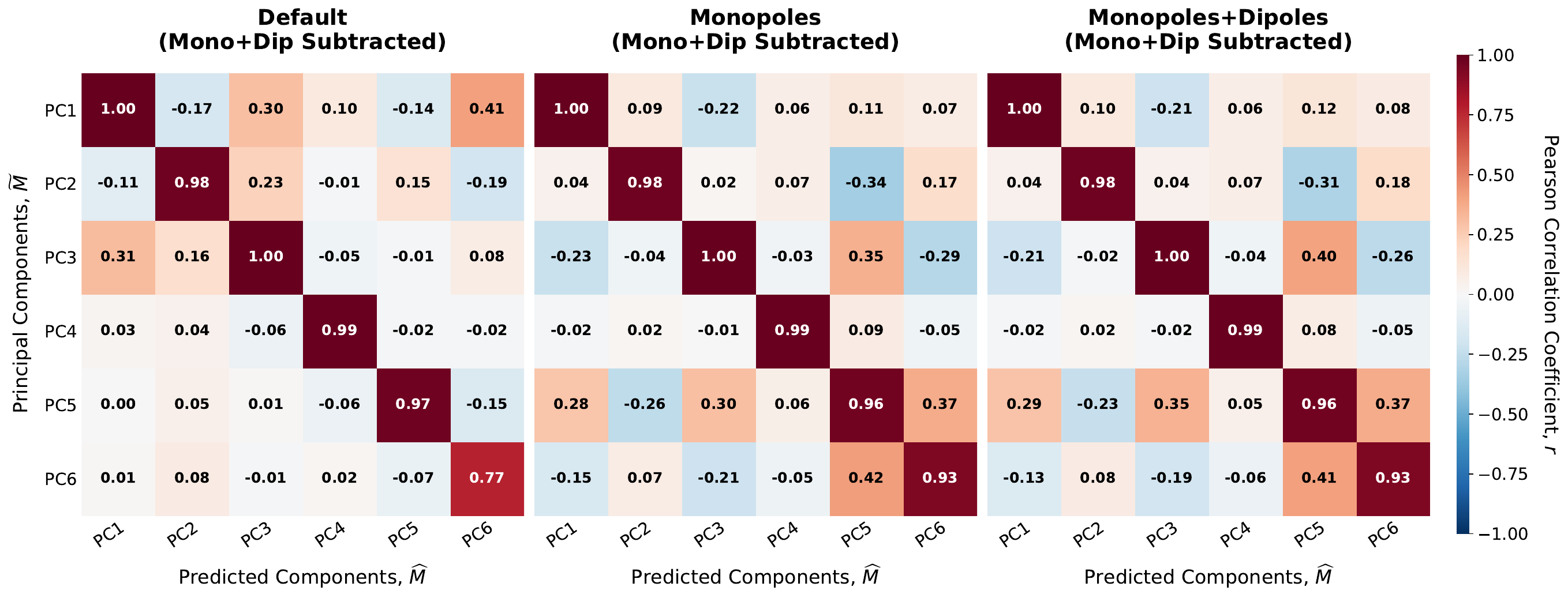}
\caption{Correlation matrices between the recovered PCA components $\widetilde{M}$ and predicted components $\widehat{M}$ after subtracting their respective monopoles and dipoles. \textit{Left:} \textit{Default} case. \textit{Middle:} \textit{Monopoles} case. \textit{Right:} \textit{Monopoles+Dipoles} case.}
\label{fig:zero_levels_corr_mats}
\end{figure}

Figure \ref{fig:zero_levels_corr_mats} presents the correlation matrices between the predicted and recovered PCs for all three cases, calculated after subtracting the monopole and dipole modes. The matrices indicate that filtering out these large-scale moments does not degrade the overall correlation between the predicted and recovered components. Because our primary scientific focus is on spatial variations at smaller angular scales, we choose not to correct for zero levels prior to running the PCA.

\section{Partial Correlation Analysis} \label{sec:appendix_fixed_magnitudes}

As discussed in Section \ref{sec:dense_molecular_clouds}, the derived column density ($N_{\rm H_2}$) and the fitted clump temperature ($T_c$) in the PGCC catalog are coupled by definition. To isolate the physical driver of the PAH preference, we perform a fixed-effect partial Spearman rank correlation analysis. For these tests, the local correlations are computed within a circular aperture of $2^\circ$ radius centered on each source, which probes a virtually identical local environment to the $4^\circ \times 4^\circ$ square patches used in Section \ref{sec:dense_molecular_clouds}.

To compute the partial Spearman correlation between $N_{\rm H_2}$ and $\eta_{\rm pref}$ while controlling for a set of confounding variables ($\mathbf{Z}$, e.g., $D$ or $T_c$), we analyze the residuals of the ranked variables. To ensure our variables were appropriately scaled before ranking, the column density was log-transformed.

Like in Section \ref{sec:dense_molecular_clouds}, we partition the sky into macroscopic blocks using a HEALPix grid $N_{\rm side}=8$. The partial correlation is computed as follows:

\begin{enumerate}
    \item All variables ($N_{H_2}$, $\eta_{\rm pref}$, and $\mathbf{Z}$) are converted to their global ranks. To remove large-scale regional variations (spatial fixed effects), we subtracted the local block mean rank from each observation. For any ranked variable $R$, the within-block adjusted rank $\tilde{R}$ for a source $i$ in sky block $k$ is given by:
    \begin{equation}
        \tilde{R}_{i,k} = R_i - \langle R \rangle_k,
    \end{equation}
    where $\langle R \rangle_k$ is the mean rank of the variable for all sources within block $k$.
    
    \item To remove the linear effects of the ranked control variables $\mathbf{Z}$, we perform ordinary least squares regressions of $\tilde{R}_{N_{\rm H_2}}$ on $\tilde{\mathbf{Z}}$ and $\tilde{R}_{\eta_{\rm pref}}$ on $\tilde{\mathbf{Z}}$. The residuals from these regressions, denoted as $\epsilon_{N_{\rm H_2}}$ and $\epsilon_{\eta_{\rm pref}}$, represent the variance in $N_{\rm H_2}$ and $\eta_{\rm pref}$ that cannot be explained by the control variables or the spatial fixed effects.
    
    \item The partial Spearman correlation coefficient, $r_s(N_{\rm H_2},\eta_{\rm pref} | \mathbf{Z})$, is simply the Pearson correlation coefficient evaluated between the residuals $\epsilon_{N_{\rm H_2}}$ and $\epsilon_{\eta_{\rm pref}}$.

    \item To estimate robust 95\% confidence intervals for our partial correlations, we utilized the spatial block-bootstrap technique described in Section \ref{sec:dense_molecular_clouds}.
\end{enumerate}

\begin{figure}
    \centering
    \includegraphics[width=.55\linewidth]{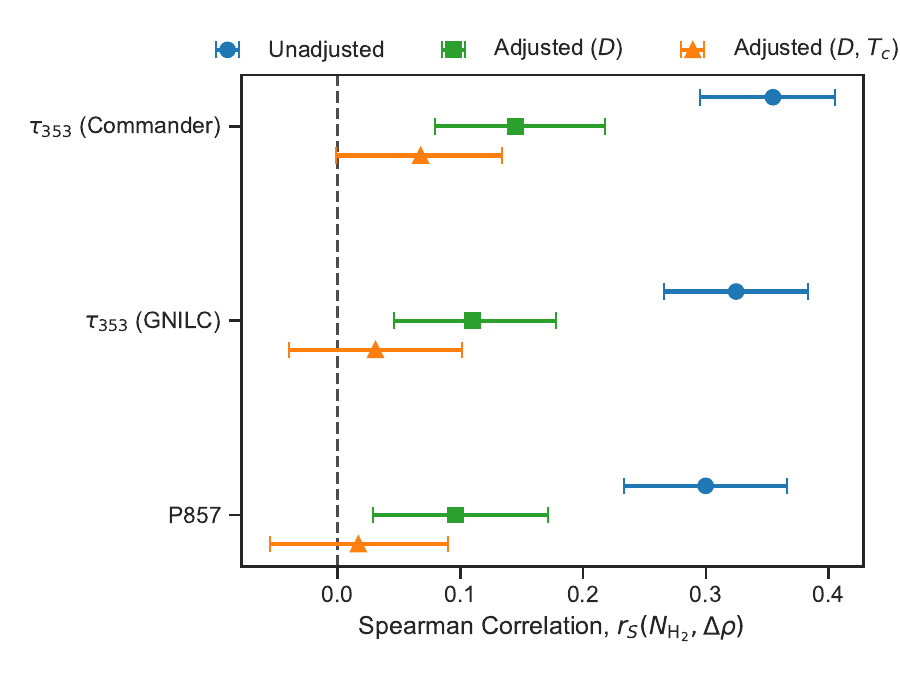}
    \caption{Partial Spearman rank correlation coefficients between the $N_{\rm H_2}$ and $\eta_{\rm pref}$ (equation \ref{eq:pah_preference}). $\rho_{\rm AME, PAH}$ is computed using the SPHEREx $3.3\,\mu$m Aromatic template. $\rho_{\rm AME, dust}$ is calculated using three different dust-templates: the \planck\ 857\,GHz intensity map (P857), and two 353\,GHz dust optical depth ($\tau_{353}$) products (GNILC and Commander). Blue circles show the unadjusted correlation. Green squares show partial correlation when controlling only for the distance ($D$). Orange triangles show the correlation when simultaneously controlling for $D$ and clump temperature ($T_c$). Error bars represent robust 95\% confidence intervals derived from a spatial block-bootstrap technique.}
    \label{fig:nh2_fixed_magnitudes}
\end{figure}

To check that our results were not driven by the dust temperature weighting of the \planck\ 857\,GHz intensity map, we repeated this analysis exchanging the 857\,GHz map with 353\,GHz dust optical depth ($\tau_{353}$) maps. We used two different $\tau_{353}$ products: one derived using the GNILC algorithm \citep{planck2016cib}, and one derived from the low-resolution \planck\ Commander dust model \citep{planck2016diffuse_components}. Figure \ref{fig:nh2_fixed_magnitudes} shows the results of the partial correlation analysis.

We first take into account the distance to the clumps (green squares). Because the tracers have a fixed angular resolution of $1^\circ$, distant clumps suffer more from beam dilution, mixing the emission from the source and the diffuse envelope. Removing the distance effect significantly reduces the apparent correlation. However, the 95\% confidence intervals remain strictly positive, hence the beam dilution effect alone cannot explain the PAH preference.

When we additionally control for the clump temperature (orange triangles) the correlation disappears. Therefore, while observational biases increases the unadjusted correlation, there is a physical driver of the AME--PAH preference which is related to the thermal environment of the cloud.

%% For this sample we use BibTeX plus aasjournalv7.bst to generate the

\bibliography{references}{}
\bibliographystyle{aasjournalv7}



\end{document}